\documentclass[letterpaper,times]{IONconf-v2}

\usepackage{amsthm}
\usepackage{multirow}
\usepackage[hidelinks]{hyperref}
\usetikzlibrary{decorations.pathreplacing}
\makeatletter
\def\ps@titlepage{\def\@oddhead{}\def\@evenhead{}\def\@oddfoot{}\def\@evenfoot{}}
\def\ps@ion{\def\@oddhead{}\def\@evenhead{}\def\@oddfoot{}\def\@evenfoot{}}
\makeatother

\newcommand{\IZbase}{IZ4}
\newcommand{\IZtwo}{\texorpdfstring{\ensuremath{\mathrm{\IZbase}_{2}}}{\IZbase-2}}
\newcommand{\IZten}{\texorpdfstring{\ensuremath{\mathrm{\IZbase}_{10\mathrm{v}}}}{\IZbase-10v}}
\newcommand{\IZter}{\texorpdfstring{\ensuremath{\mathrm{\IZbase}_{\mathrm{ter}}}}{\IZbase-ter}}
\newcommand{\PIZtwo}{\texorpdfstring{\textrm{P-}\IZtwo}{P-\IZbase-2}}
\newcommand{\PIZten}{\texorpdfstring{\textrm{P-}\IZten}{P-\IZbase-10v}}
\newcommand{\PIZter}{\texorpdfstring{\textrm{P-}\IZter}{P-\IZbase-ter}}
\newcommand{\CIZten}{\texorpdfstring{\textrm{C-}\IZten}{C-\IZbase-10v}}

\newcommand{\Z}{\mathbb{Z}}
\newcommand{\F}{\mathbb{F}}
\newcommand{\tr}{\operatorname{tr}}
\newcommand{\MSB}{\operatorname{MSB}}

\newcommand{\GR}{\mathrm{GR}}
\newcommand{\calA}{\mathcal{A}}
\newcommand{\calD}{\mathcal{D}}
\newtheorem{lemma}{Lemma}
\newtheorem{theorem}{Theorem}

\theoremstyle{definition}

\newif\ifextended
\extendedtrue

\articletype{Original paper}
\received{}
\revised{}
\accepted{}
\doi{}
\journalname{NAVIGATION}
\journalvolume{}
\journalnumber{}

\title{Low-Correlation $\mathbb{Z}_4$-Linear Candidate Spreading Codes for the LunaNet Augmented Forward Signal}

\author[1]{P. Vijay Kumar*}
\author[2]{Sugandh Mishra}
\author[3]{Dileep Dharmappa}
\authormark{KUMAR \textsc{et al}}

\address[1]{Department of Electrical Communication Engineering, Indian Institute of Science, Bengaluru, India}
\address[2]{Space Applications Centre, Indian Space Research Organisation, Ahmedabad, India}
\address[3]{ISRO Telemetry, Tracking and Command Network, Indian Space Research Organisation, Bengaluru, India}

\corres{*P. Vijay Kumar, Indian Institute of Science, Bengaluru 560012, India.\\ \email{pvk1729@gmail.com}}

\begin{document}

\abstract[Abstract]{The LunaNet Signal-in-Space (LSIS) Recommended Standard calls for spreading codes of length 2046 for data, and 10\,230 and 1500, respectively, for the primary and tertiary pilot codes. For each of the three lengths, we present a family of spreading codes derived from $\mathbb{Z}_4$-linear sequences. For the two primary codes, the algebraic nature of the construction guarantees low even auto- and cross-correlation values as well as symbol balance. All maximum even and odd auto- and cross-correlation magnitudes are lower for the new codes than for the corresponding LSIS codes; the maximum even correlation magnitude is lower by 10.2~dB at length 2046 and by 4.5~dB at length 10\,230. The new codes also achieve a better overall Galileo spreading-code selection criterion score. The tertiary codes outperform the LSIS tertiary codes in all even full-period and partial-period correlation measures. All three families can be generated using binary shift registers.}


\maketitle

\ifextended
\noindent\textit{Submitted to NAVIGATION, Journal of the Institute of Navigation. See navi.ion.org. In this version, the appendices have been expanded to include complete proofs, and Appendix~\ref{app:8ms} has been added.}
\fi

\section{Introduction}\label{sec:intro}

LunaNet is the framework, developed jointly by NASA, ESA, and JAXA, under which independent providers will offer communication and positioning, navigation, and timing (PNT) services to users who are stationed on the Moon or in its vicinity.  The LunaNet Signal-in-Space (LSIS) Recommended Standard~\parencite{LSIS2025} specifies the format of the navigation signal.  In the LSIS standard, the navigation signal is termed the Augmented Forward Signal (AFS).  The rationale underlying the design specified within the LSIS standard is discussed in \textcite{Dafesh2024,Dafesh2024InsideGNSS,Dafesh2025ITM}.

\begin{figure}[htb]
\centering
\begin{tikzpicture}[x=1cm, y=1cm, font=\footnotesize,
  cell/.style={draw, minimum height=0.5cm, inner sep=0pt, anchor=south west},
  lab/.style={anchor=east, align=right, text width=2.2cm},
  zoom/.style={densely dashed, gray}]
\foreach \i in {0,...,5} {
  \node[cell, minimum width=1.5cm] at (1.5*\i, 3.6) {$c_{\i}$};
}
\node at (9.75, 3.85) {$\cdots$};
\node[cell, minimum width=1.5cm] at (10.5, 3.6) {$c_{1499}$};
\draw[decorate, decoration={brace, amplitude=4pt}] (0, 4.2) -- (12, 4.2)
  node[midway, above=4pt] {1500 chips, 8~ms each: one 12~s frame};
\node[lab] at (-0.15, 3.85) {AFS-Q\\ tertiary};
\draw[zoom] (0, 3.6) -- (0, 2.7);
\draw[zoom] (1.5, 3.6) -- (12, 2.7);
\foreach \i in {0,...,3} {
  \node[cell, minimum width=3cm] at (3*\i, 2.2) {$s_{\i}$};
}
\node[lab] at (-0.15, 2.45) {AFS-Q\\ secondary};
\foreach \i in {0,...,3} {
  \node[cell, minimum width=3cm] at (3*\i, 1.0) {10\,230 chips};
}
\node[lab] at (-0.15, 1.25) {AFS-Q\\ primary};
\foreach \i in {0,...,3} {
  \node[cell, minimum width=3cm] at (3*\i, -0.4) {2046 chips $\times\, d_{\i}$};
}
\node[lab] at (-0.15, -0.15) {AFS-I\\ primary};
\draw[->] (0, -0.75) -- (12.3, -0.75) node[right] {$t$};
\foreach \i/\v in {0/0,1/2,2/4,3/6,4/8} { \draw (3*\i, -0.68) -- (3*\i, -0.82) node[below] {\v~ms}; }
\end{tikzpicture}
\caption{The tiered AFS spreading codes \parencite[Fig.~4]{LSIS2025}. In the AFS-Q signal, each 2~ms period of the 10\,230-chip primary code is multiplied by one chip of the 4-chip secondary code, and each 8~ms secondary period by one chip of the 1500-chip tertiary code, so that the tertiary code spans 12~s. In the AFS-I signal, each 2~ms period of the 2046-chip primary code carries one data symbol $d_k$.}
\label{fig:tiered}
\end{figure}
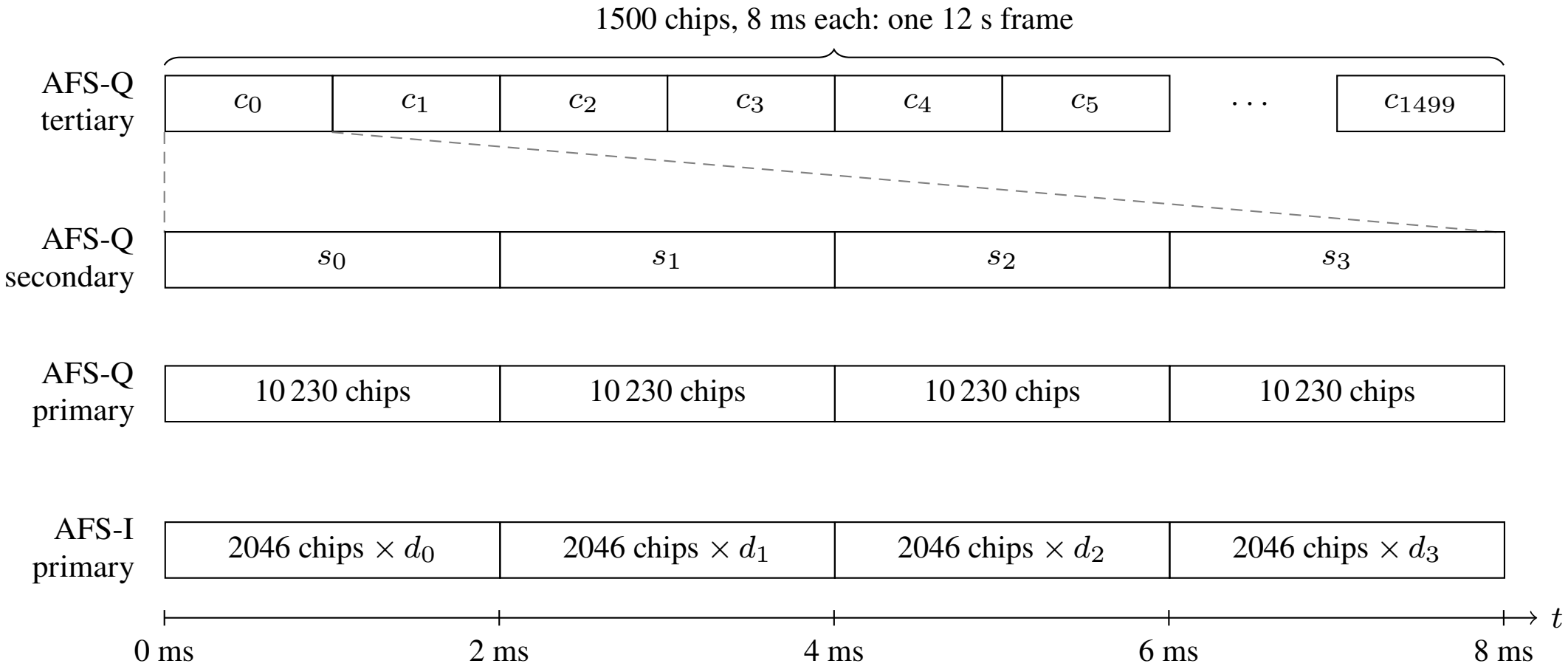

The AFS is transmitted on a carrier at 2492.028 MHz and consists of two components, each of which is BPSK modulated.  The data component carries the navigation message while the pilot component aids acquisition and tracking. The in-phase component (AFS-I) employs a $2046$-chip spreading code at a chipping rate of 1.023~Mcps.  It carries $500$ symbols per second of navigation data, with one symbol per period of the $2046$-chip spreading code. The quadrature component (AFS-Q) is a pilot at 5.115~Mcps, employing a $10\,230$-chip primary code overlaid with a $4$-chip secondary code and a $1500$-chip tertiary code.  Thus, the duration of one period of the tertiary code is 12~s.  The three code lengths are listed in Table~\ref{tab:afs} along with the corresponding spreading codes presented in this paper.  Figure~\ref{fig:tiered} shows the tiered structure of the spreading codes making up the pilot signal as well as the AFS-I primary code.

\begin{table}[htb]
\caption{Spreading Codes of the LunaNet AFS \parencite{LSIS2025} and the Proposed Codes}
\label{tab:afs}
\begin{tblr}{colspec={X[1.5,l]X[0.9,c]X[0.9,c]X[0.7,c]X[1.6,l]X[0.8,l]},width=\textwidth,
row{even}={white,font=\small},row{odd}={bg=black!10,font=\small},
row{1}={bg=black!20,font=\bfseries\small},hline{Z}={1pt,solid,black!60},rowsep=3pt}
Component & Length (chips) & Chip rate & Period & LSIS code & Proposed \\
AFS-I primary (data) & 2046 & 1.023 Mcps & 2 ms & Gold 2047, short-cycled & \IZtwo \\
AFS-Q primary (pilot) & 10\,230 & 5.115 Mcps & 2 ms & Weil (prime 10\,223), padded & \IZten \\
AFS-Q secondary & 4 & 500 cps & 8 ms & Barker code (cyclic shift of 1110) & unchanged \\
AFS-Q tertiary & 1500 & 125 cps & 12 s & Weil (prime 1499), padded & \IZter \\
\end{tblr}
\end{table}

The lengths of the AFS spreading codes are not achievable using classical algebraic approaches to code construction, as such approaches typically yield lengths equal to the size of an algebraic object, such as a finite field or Galois ring, or to the size of a multiplicative subgroup within the field or ring. The spreading codes incorporated into the LSIS recommended standard are obtained by short-cycling or padding codes of nearby algebraic lengths, as described below:
\begin{enumerate}
    \item The AFS-I codes are $2047$-chip Gold codes, short-cycled to $2046$ chips.
    \item The AFS-Q primary codes are the same as the GPS L1C pilot codes: Weil codes that are built from the Legendre sequence of prime length $10223$ and padded by $7$ chips to achieve length $10\,230$ chips~\parencite{Rushanan2006}.
    \item The tertiary codes are Weil codes of prime length 1499, appended by one additional chip to achieve length $1500$.
\end{enumerate}

\subsection{Performance Criteria}\label{sec:criteria}
The performance criteria commonly used to judge a family of spreading codes relate to family size, symbol balance, odd- and even-correlation, and ease of generation.  Let
\[
  \mathcal{S} = \bigl\{\, \{s_i(t)\} \;\big|\; 1 \le i \le M \,\bigr\}
\]
be a family of $M$ binary sequences, $s_i(t) \in \{0,1\}$, each of length $L$. Throughout, the time index $t$ is taken modulo $L$, so that $s_i(t + L) = s_i(t)$. The transmitted, or signed, sequence associated with the binary sequence $\{s_i(t)\}$ is the $\pm 1$-valued sequence $\{(-1)^{s_i(t)}\}$, and the balance and correlation measures below are computed with respect to the signed sequences.

\paragraph{Symbol Balance.} The symbol balance of the sequence $\{s_i(t)\}$ is determined by the quantity
\begin{equation}\label{eq:balance-def}
  B_i = \sum_{t=0}^{L-1} (-1)^{s_i(t)} .
\end{equation}
We will refer to $|B_i|$ as the balance of the sequence $\{s_i(t)\}$, and to $B_{\max} = \max_i |B_i|$ as the maximum balance of the family. A sequence with $|B_i| = 0$ is perfectly balanced, and the family is balanced to within $b$ if $|B_i| \le b$ for every $i$.

\paragraph{Even and Odd Correlation.} The even (periodic) correlation of the sequences $\{s_i(t)\}$ and $\{s_j(t)\}$ at shift $\tau$, $0 \le \tau \le L-1$, is given by
\begin{equation}\label{eq:even-def}
  R_{i,j}(\tau) = \sum_{t=0}^{L-1} (-1)^{s_i(t+\tau) + s_j(t)} .
\end{equation}
For $i = j$ this is the even autocorrelation of $\{s_i(t)\}$, and for $i \ne j$ the even cross-correlation of $\{s_i(t)\}$ and $\{s_j(t)\}$. Note that $R_{i,i}(0) = L$.
The odd correlation of $\{s_i(t)\}$ and $\{s_j(t)\}$ at shift $\tau$, $0 \le \tau \le L-1$, is given by
\begin{equation}\label{eq:odd-def}
  \hat R_{i,j}(\tau) = \sum_{t=0}^{L-1-\tau} (-1)^{s_i(t+\tau) + s_j(t)} \;-\; \sum_{t=L-\tau}^{L-1} (-1)^{s_i(t+\tau-L) + s_j(t)} .
\end{equation}
A receiver encounters odd correlations when the incoming spreading code changes sign between consecutive periods. This could be caused by a change in either data or overlay symbol.  As before, the odd correlation is called an autocorrelation for $i = j$ and a cross-correlation for $i \ne j$. The four commonly used figures of merit for even and odd correlation are
\begin{align}
  \mathrm{EACR} &= \max_{i,\ \tau \neq 0} \bigl|R_{i,i}(\tau)\bigr| , &
  \mathrm{OACR} &= \max_{i,\ \tau \neq 0} \bigl|\hat R_{i,i}(\tau)\bigr| , \label{eq:eacr}\\
  \mathrm{ECCR} &= \max_{i \neq j,\ \tau} \bigl|R_{i,j}(\tau)\bigr| , &
  \mathrm{OCCR} &= \max_{i \neq j,\ \tau} \bigl|\hat R_{i,j}(\tau)\bigr| , \label{eq:eccr}
\end{align}
where $1 \le i, j \le M$ and $0 \le \tau \le L-1$, with $\tau \neq 0$ for the autocorrelations.
These quantities are commonly listed in dB relative to the length. For example, a value of $\mathrm{ECCR} = 66$ at length $L = 2046$ corresponds in dB to $20\log_{10}(\frac{66}{2046})=-29.83$~dB.

\paragraph{Partial-Period (p-p) Correlation.} The tertiary code is a periodic overlay code that is not modulated by data, so only the even correlation measures EACR, ECCR apply.  Partial-period correlation over a partial period or window of length $W$ is often used to acquire the tertiary or overlay code, and the associated performance measures are defined below. For a window starting at chip $u$, $0 \le u \le L-1$, and a shift $\tau$, $0 \le \tau \le L-1$, we have the associated partial-period correlation:
\begin{equation}\label{eq:pp-def}
  P_{i,j}(u, \tau; W) = \sum_{t=u}^{u+W-1} (-1)^{s_i(t+\tau) + s_j(t)} ,
\end{equation}
with all indices computed modulo $L$. It is called the partial-period (p-p) autocorrelation for $i = j$ and the p-p cross-correlation for $i \ne j$. The corresponding figures of merit are
\begin{align}
  \mathrm{PP\text{-}ACR}_W &= \max_{1 \le i \le M}\ \max_{0 \le u \le L-1}\ \max_{1 \le \tau \le L-1} \bigl|P_{i,i}(u, \tau; W)\bigr| , \label{eq:pacr}\\
  \mathrm{PP\text{-}CCR}_W &= \max_{\substack{1 \le i, j \le M \\ i \ne j}}\ \max_{0 \le u \le L-1}\ \max_{0 \le \tau \le L-1} \bigl|P_{i,j}(u, \tau; W)\bigr| , \label{eq:pccr}
\end{align}
and are often reported in dB relative to the window length $W$. The LSIS standard does not specify partial-period correlation properties. \textcite{Dafesh2025ITM} have found that 22--50 tertiary symbols suffice for synchronization.  With this in mind, we study here the partial-period correlation properties of the tertiary codes for window lengths $W=50$ and $W=100$.

\paragraph{Galileo Selection Criteria.} We also compare the families using the five spreading-code selection criteria developed for Galileo \parencite{Soualle2005}. Mathematical expressions for the measures are given in Appendix~\ref{app:galileo}.
\begin{enumerate}
\item $\mathrm{AMEWSD}^{\mathrm{MP}}$: denotes the average mean excess Welch-square distance for multipath.  This criterion measures the autocorrelation sidelobes that exceed the Welch bound and is relevant to acquisition.
\item $\mathrm{AMEWSD}^{\mathrm{CT}}$: denotes the average mean excess Welch-square distance for cross-talk.  This criterion measures the cross-correlation sidelobes that exceed the Welch bound and is also relevant to acquisition.
\item $\mathrm{AMF}^{\mathrm{MP}}$: denotes the average merit factor (MF) relevant to combating multipath. This criterion measures the autocorrelation energy in the neighborhood of the correlation peak and is relevant to tracking in the presence of multipath.
\item $\mathrm{AMF}^{\mathrm{CT}}$: denotes the average merit factor associated with cross-talk or interference. This criterion measures the cross-correlation energy and is relevant to tracking.
\item AELW: denotes the average excess line weight and measures how far the code spectrum rises above that of a random code.  This is a measure of the code's vulnerability to narrow-band interference.
\end{enumerate}
The computation of the four correlation criteria includes both even and odd correlation.  While \textcite{Soualle2005} also average them over a range of Doppler offsets, we evaluate them here at zero Doppler, as we do for all the other figures of merit considered in this paper. The magnitudes of the five measures differ widely in scale.  For this reason, we express each criterion as a percentage deviation from its mean, where the mean is computed over the LSIS and proposed families.   The five percentages are averaged into a single score with equal weight given to each criterion.
A negative score for a family, that is, a value below the mean, means that the family is overall better than the other family compared.

\subsection{Proposed Codes}\label{sec:proposed}
All of the codes proposed in this paper are derived from linear quaternary sequences. By a linear quaternary sequence, we will mean a sequence whose symbol alphabet is the set $\mathbb{Z}_4 = \{0,1,2,3\}$ of integers modulo $4$ and which can be generated using a linear-feedback shift register with arithmetic carried out modulo~4.  There exist families of linear quaternary sequences that have correlation close to the Welch bound \parencite{Welch1974,Sole1989,BoztasHammonsKumar1992,HellesethKumar1998}. This is lower by a factor of about $\sqrt{2}$ than that of the best binary families of comparable size and period, such as Gold codes. Thus, enlarging the symbol alphabet of the signed sequence from $\{\pm 1\}$ to $\{\imath^a : a \in \Z_4\}$ can result in a significant improvement in even correlation properties. The periods of quaternary sequences are naturally of the form $2^m - 1$ and $2(2^m - 1)$, for example $1023$ and $2046$ when $m=10$.

There are different means of generating binary sequences from quaternary sequences.  In the approach adopted here, binary sequences are derived by taking the Most Significant Bit (MSB) of each quaternary symbol. We will refer to binary sequences so derived as $\mathbb{Z}_4$-linear sequences.  A $\mathbb{Z}_4$-linear family is a nonlinear family as the MSB operation is a nonlinear operation.
In earlier work we showed that interleaving $\mathbb{Z}_4$-linear sequences using the Chinese Remainder Theorem (CRT) gives binary families at lengths that are multiples of 1023 with proven low correlation, in a paper published in the IEEE Transactions on Information Theory \parencite{KumarDharmappaMishra2024}.  We refer to any family so constructed as an Interleaved $\mathbb{Z}_4$-linear sequence family, abbreviated IZ4. One such IZ4 family of length 10\,230 is used in the NavIC L1 signal \parencite{NavICL1ICD2023}. In the present paper, we design an IZ4 family of 210 binary codes for each AFS length.  We use IZ4$_d$ to denote an IZ4 family of length $d \times 1023$. Thus \IZtwo\ has length 2046 and \IZten\ has length 10\,230. The subscript v denotes that the sequence family \IZten\ presented here is a variant of the IZ4 construction presented in \textcite{KumarDharmappaMishra2024}.
 \begin{itemize}
\item \IZtwo\ (length 2046): each sequence is obtained by applying the MSB map to a quaternary sequence of length 2046 drawn from an appropriately chosen subset of the sequences belonging to Family~$\mathcal{D}$ \parencite{TangUdaya2007}. We use this notation since each such sequence can be shown to be an interleaving of two $\mathbb{Z}_4$-linear sequences of length $1023$. The same construction, with a different primitive polynomial and parameter $\theta$, appears in our earlier arXiv preprint \parencite{KumarMishraDharmappaArXiv}. The 210 codes presented here are a revised selection made for the LSIS recommended standard.
\item \IZten\ (length 10\,230): this family is obtained through Chinese-Remainder-Theorem (CRT) based interleaving of five length-2046 sequences.  One difference from the construction in \textcite{KumarDharmappaMishra2024} is that in the present paper, the sequences being interleaved are not constrained to be distinct. This increases the size of the parent family from $170$ in the prior construction to $256$ (the parent family \PIZten), while keeping even correlations bounded in magnitude by $266$ ($-31.7$~dB).
\item \IZter\ (length 1500): this family is derived by suitably truncating a period-2046 $\mathbb{Z}_4$-linear sequence of the same kind as \IZtwo\ to 1500 chips.
\end{itemize}

In a recent paper, \textcite{Dafesh2026} propose a new 210-code family of length 10\,230 for AFS-Q, selected through a search procedure. Besides the maxima, they characterize each family by the distribution of all its correlation magnitudes. All even and odd auto- and cross-correlation magnitudes of the family are pooled together, and the 99th and 99.9th percentiles of this distribution are reported, i.e., the values below which 99\,\% and 99.9\,\% of the pooled correlation magnitudes lie.
We report these pooled percentiles, along with the maxima, for the primary-code families presented here as well.

Finally, in terms of ease of implementation, all three sequence families are simply generated using binary shift registers.

The principal contributions of this paper are the selection of balanced 210-code families having the three specified AFS lengths, the enlarged interleaved family \IZten\ with its proven even-correlation bound, the search-based tertiary codes, and a full comparison against the codes in the LSIS recommended standard.

\section{Summary of Results}\label{sec:results}

In this section, we present results comparing the performance of the spreading code families constructed here against those described in the LSIS standard. All code families constructed here as well as those specified in the LSIS standard have size $210$.  The construction of the three new code families is described in Section~\ref{sec:families}.

\subsection{The Primary Codes}\label{sec:results-primary}

Table~\ref{tab:res-primary} compares the two primary-code families having respective lengths $2046$ and $10\,230$ with the corresponding LSIS codes with respect to maximum correlation magnitude measures: EACR, ECCR, OACR, OCCR as well as the Galileo spreading-code selection criterion score (GSC).

\paragraph{Additional Measures: Pooled Percentiles.} Also listed in the table are pooled correlation percentile values defined as follows:
Following \textcite{Dafesh2026}, for a family of $M$ codes of length $L$, let
\begin{align*}
  \mathcal{A} &= \bigl\{\, |R_{i,i}(\tau)|,\ |\hat R_{i,i}(\tau)| \;:\; 1 \le i \le M,\ 1 \le \tau \le L-1 \,\bigr\}, \\
  \mathcal{C} &= \bigl\{\, |R_{i,j}(\tau)|,\ |\hat R_{i,j}(\tau)| \;:\; 1 \le i < j \le M,\ 0 \le \tau \le L-1 \,\bigr\}
\end{align*}
be the multisets (i.e., values counted with multiplicity) of the autocorrelation and cross-correlation
magnitudes, of sizes $2M(L-1)$ and $M(M-1)L$ respectively. For a finite multiset $\mathcal{X}$ and a fraction $q$, $0 < q < 1$, the $(100 \times q)$th percentile of $\mathcal{X}$ is the smallest value that at least a fraction $q$ of its elements do not exceed:
\[
  P_q(\mathcal{X}) = \min\bigl\{\, r \;:\; \bigl|\{x \in \mathcal{X} : x \le r\}\bigr| \ge q\,|\mathcal{X}| \,\bigr\}.
\]
The table lists the pooled percentiles $P_{0.99}$ and $P_{0.999}$ of $\mathcal{A}$ (the pooled ACR values) and of $\mathcal{C}$ (the pooled CCR values) in dB.

\begin{table}[htb]
\caption{Primary Codes: Correlation in dB Relative to the Code Length, and Galileo Selection Criterion (GSC) Score.  The listed gain is the LSIS dB value minus the IZ4 value; a positive gain means lower correlation (or a lower, better GSC score) for IZ4. The GSC score is measured differently: it is the percentage deviation from the mean of the two families compared, and its gain is measured in percentage points. The pooled percentiles follow \textcite{Dafesh2026}.}
\label{tab:res-primary}
\begin{tblr}{colspec={X[2.1,l]X[c]X[c]X[0.8,c]X[c]X[c]X[0.8,c]},width=\textwidth,
row{even}={white,font=\small},row{odd}={bg=black!10,font=\small},
row{1,2}={bg=black!20,font=\bfseries\small},hline{7,8}={0.6pt,solid,black},hline{Z}={1pt,solid,black!60},rowsep=2pt,
cell{1}{2}={c=3}{c},cell{1}{5}={c=3}{c},vline{2,5}={0.6pt,solid,black}}
 & Length 2046 (AFS-I) & & & Length 10\,230 (AFS-Q) & & \\
Measure & LSIS & \IZtwo & Gain & LSIS & \IZten & Gain \\
EACR (dB) & $-21.82$ & $-29.83$ & $+8.01$ & $-31.07$ & $-31.83$ & $+0.76$ \\
ECCR (dB) & $-19.61$ & $-29.83$ & $+10.22$ & $-27.21$ & $-31.70$ & $+4.49$ \\
OACR (dB) & $-21.92$ & $-24.07$ & $+2.15$ & $-28.03$ & $-28.51$ & $+0.48$ \\
OCCR (dB) & $-19.61$ & $-20.64$ & $+1.03$ & $-26.22$ & $-27.21$ & $+0.99$ \\
GSC score (\%) & $+8.43$ & $-8.43$ & $+16.86$ & $+1.20$ & $-1.20$ & $+2.40$ \\
Pooled ACR, 99\,\% (dB) & $-25.71$ & $-26.22$ & $+0.51$ & $-33.12$ & $-32.67$ & $-0.45$ \\
Pooled ACR, 99.9\,\% (dB) & $-23.68$ & $-24.63$ & $+0.95$ & $-31.19$ & $-30.71$ & $-0.48$ \\
Pooled CCR, 99\,\% (dB) & $-25.55$ & $-26.05$ & $+0.50$ & $-32.31$ & $-32.03$ & $-0.28$ \\
Pooled CCR, 99.9\,\% (dB) & $-23.68$ & $-23.68$ & $0.00$ & $-30.26$ & $-30.54$ & $+0.28$ \\
\end{tblr}
\end{table}

As can be seen, every correlation maximum is lower for the proposed IZ4$_d$ codes than for the LSIS codes. The largest gains are in the even correlation guaranteed by the construction:  10.2~dB in ECCR at length 2046 and 4.5~dB at length 10\,230. In the pooled percentiles, \IZtwo\ outperforms the LSIS codes in three measures and equals them in the fourth. The \IZten\ family is better in one measure and within 0.5~dB in the other three. Both families have maximum symbol balance $B_{\max} = 2$, against $B_{\max} = 66$ for the short-cycled Gold codes of the LSIS.

\paragraph{Galileo Selection Criteria.} We also evaluate the five Galileo spreading-code selection criteria \parencite{Soualle2005}, which are combined into a single overall GSC score in Table~\ref{tab:res-primary}. For each criterion, the score of a family is its percentage deviation from the mean of the two families compared, and the five deviations are averaged with equal weights. Here again, lower is better, and as can be seen in terms of overall score, the IZ4 families outperform the LSIS codes.  %

\subsection{The Tertiary Codes}\label{sec:results-tert}

In the case of the tertiary codes, only even full-period correlation and partial-period correlation over windows of length $W$ chips are of interest (Section~\ref{sec:criteria}).  Table~\ref{tab:res-tert} compares \IZter\ with the Weil tertiary codes of the LSIS. All tertiary codes are perfectly balanced, $B_{\max} = 0$.  As can be seen, across all measures, the \IZter\ family outperforms the corresponding LSIS codes.

\begin{table}[htb]
\caption{Tertiary Codes of Length 1500: Maximum Even and Partial-Period Correlation in dB, relative to the code length 1500 for EACR and ECCR and to the p-p window length $W$ for the partial-period measures; partial-period correlation is maximized over all window starts and shifts.}
\label{tab:res-tert}
\begin{tblr}{colspec={X[1.3,l]X[c]X[c]X[0.7,c]},width=0.7\textwidth,
row{even}={white,font=\small},row{odd}={bg=black!10,font=\small},
row{1}={bg=black!20,font=\bfseries\small},hline{4}={0.6pt,solid,black},hline{Z}={1pt,solid,black!60},rowsep=2pt}
Measure & LSIS (Weil) & \IZter & Gain \\
EACR (dB) & $-20.12$ & $-22.85$ & $+2.74$ \\
ECCR (dB) & $-17.33$ & $-18.42$ & $+1.09$ \\
PP-ACR$_{50}$ (dB) & $-1.51$ & $-3.35$ & $+1.84$ \\
PP-CCR$_{50}$ (dB) & $-0.72$ & $-1.94$ & $+1.21$ \\
PP-ACR$_{100}$ (dB) & $-4.44$ & $-7.13$ & $+2.69$ \\
PP-CCR$_{100}$ (dB) & $-4.15$ & $-5.35$ & $+1.20$ \\
\end{tblr}
\end{table}

\subsection{Coexistence with the LSIS Codes}\label{sec:results-coex}

To check for compatibility between the LSIS and the new spreading code families, we compute cross-correlation values across the two sequence families.
The largest even cross-correlation between a proposed code and an LSIS code of the same length is listed in Table~\ref{tab:coex}. As a reference point, we also tabulate the largest even cross-correlation within the LSIS family itself.

\begin{table}[htb]
\caption{Largest Even Cross-Correlation Magnitude (in dB) Between the Proposed and LSIS Codes of the Same Length. The bottom row shows, by way of comparison, the value of ECCR for the LSIS codes by themselves.}
\label{tab:coex}
\begin{tblr}{colspec={X[1.5,l]X[c]X[c]X[c]},width=0.8\textwidth,
row{even}={white,font=\small},row{odd}={bg=black!10,font=\small},
row{1}={bg=black!20,font=\bfseries\small},hline{Z}={1pt,solid,black!60},rowsep=2pt}
 & Length 2046 & Length 10\,230 & Length 1500 \\
Worst-case cross-correlation between LSIS and proposed codes & $-19.37$ & $-24.66$ & $-16.83$ \\
ECCR value for LSIS code family  & $-19.61$ & $-27.21$ & $-17.33$ \\
\end{tblr}
\end{table}

\subsection{Implementation}\label{sec:results-impl}

All three families can be generated using shift registers. Each family can be generated in two equivalent ways.  In the first approach, the most significant bit of a sequence is produced by a linear feedback shift register over $\Z_4$, which explains why the codes are called $\Z_4$-linear. An alternative, more hardware-friendly approach is to use a pair of coupled binary shift registers.  Both approaches are described below.

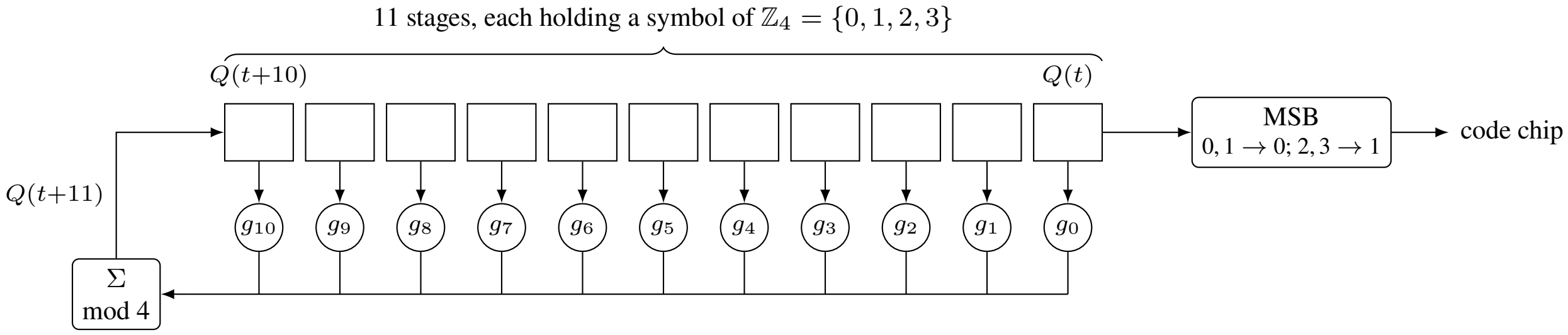
\begin{figure}[htb]
\centering
\begin{tikzpicture}[x=1cm, y=1cm, font=\footnotesize,
  qs/.style={draw, minimum width=0.72cm, minimum height=0.6cm, inner sep=0pt},
  mul/.style={circle, draw, inner sep=0pt, minimum size=0.5cm, font=\scriptsize},
  blk/.style={draw, rounded corners=2pt, align=center, inner sep=3pt},
  >=latex]
\foreach \j in {0,...,10} {
  \pgfmathtruncatemacro{\k}{10-\j}
  \node[qs] (q\j) at (0.85*\j, 0) {};
  \node[mul] (g\j) at (0.85*\j, -1.0) {$g_{\k}$};
  \draw[->] (q\j.south) -- (g\j.north);
  \draw (g\j.south) -- (0.85*\j, -1.7);
}
\node[font=\scriptsize, above=1pt] at (q0.north) {$Q(t{+}10)$};
\node[font=\scriptsize, above=1pt] at (q10.north) {$Q(t)$};
\draw[decorate, decoration={brace, amplitude=4pt}] (-0.36, 0.75) -- (8.86, 0.75)
  node[midway, above=5pt] {11 stages, each holding a symbol of $\Z_4 = \{0,1,2,3\}$};
\draw (8.5, -1.7) -- (-0.75, -1.7);
\node[blk] (add) at (-1.5, -1.7) {$\Sigma$\\ mod 4};
\draw[->] (-0.75, -1.7) -- (add.east);
\draw[->] (add.north) |- node[pos=0.25, left, font=\scriptsize] {$Q(t{+}11)$} (q0.west);
\node[blk] (msb) at (10.85, 0) {MSB\\[-1pt] {\scriptsize 0,\,1 $\to$ 0;\ 2,\,3 $\to$ 1}};
\draw[->] (q10.east) -- (msb.west);
\draw[->] (msb.east) -- ++(0.6, 0) node[right] {code chip};
\end{tikzpicture}
\caption{Generating the \IZtwo\ codes using an 11-stage linear feedback shift register over $\Z_4$, with output of the shift register fed to the most significant bit map. All 210 codes share the linear feedback shift register and differ only in the initial conditions of the shift register.}
\label{fig:impl2046-z4}
\end{figure}

\paragraph{Length 2046: $\Z_4$-Linear Description.} Every \IZtwo\ code is the most significant bit of a sequence produced by a single 11-stage linear feedback shift register over $\Z_4$, as shown in Figure~\ref{fig:impl2046-z4}. Each stage holds a quaternary symbol in $\{0,1,2,3\}$, and the feedback is given by
\begin{equation}
  Q(t+11) = \sum_{i=0}^{10} g_i\, Q(t+i) \pmod{4}, \qquad g_i \in \Z_4 .
\end{equation}
Thus the sequence is generated linearly over $\Z_4$.  It is only the final MSB map that is nonlinear. All 210 codes use the same register and the same feedback, and differ only in the initial conditions of the shift register. The precise recursion is given in Section~\ref{sec:iz2-regs}.

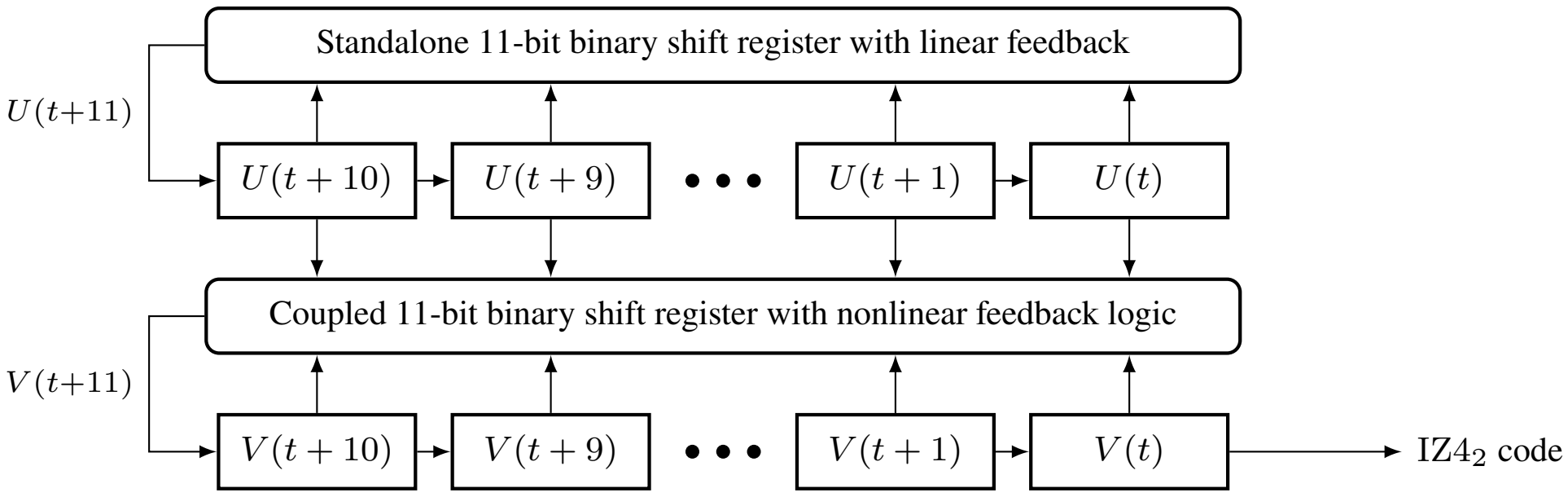
\begin{figure}[htb]
\centering
\begin{tikzpicture}[x=1cm, y=1cm, font=\footnotesize,
  reg/.style={draw, thick, minimum width=1.6cm, minimum height=0.6cm, inner sep=0pt},
  wide/.style={draw, thick, rounded corners=3pt, minimum width=8.4cm, minimum height=0.6cm, align=center},
  >=latex]
\def\xa{0}\def\xb{1.9}\def\xc{4.7}\def\xd{6.6}
\node[wide] (lin) at (3.3, 2.9) {Standalone 11-bit binary shift register with linear feedback};
\foreach \n/\x/\l in {a/\xa/{+10}, b/\xb/{+9}, c/\xc/{+1}, d/\xd/{}} { \node[reg] (u\n) at (\x, 1.8) {$U(t\l)$}; }
\draw[->] (ua) -- (ub); \draw[->] (uc) -- (ud);
\foreach \x in {3.05,3.3,3.55} { \fill (\x, 1.8) circle (1.6pt); }
\foreach \n in {a,b,c,d} { \draw[->] (u\n.north) -- (u\n.north |- lin.south); }
\draw[->] (lin.west) -- ++(-0.45,0) |- node[pos=0.25, left, font=\scriptsize] {$U(t{+}11)$} (ua.west);
\node[wide] (nl) at (3.3, 0.7) {Coupled 11-bit binary shift register with nonlinear feedback logic};
\foreach \n in {a,b,c,d} { \draw[->] (u\n.south) -- (u\n.south |- nl.north); }
\foreach \n/\x/\l in {a/\xa/{+10}, b/\xb/{+9}, c/\xc/{+1}, d/\xd/{}} { \node[reg] (v\n) at (\x, -0.4) {$V(t\l)$}; }
\draw[->] (va) -- (vb); \draw[->] (vc) -- (vd);
\foreach \x in {3.05,3.3,3.55} { \fill (\x, -0.4) circle (1.6pt); }
\foreach \n in {a,b,c,d} { \draw[->] (v\n.north) -- (v\n.north |- nl.south); }
\draw[->] (nl.west) -- ++(-0.45,0) |- node[pos=0.25, left, font=\scriptsize] {$V(t{+}11)$} (va.west);
\draw[->] (vd.east) -- ++(1.4,0) node[right] {\IZtwo\ code};
\end{tikzpicture}
\caption{Implementing the \IZtwo\ codes using two coupled 11-bit binary shift registers. The first shift register has linear feedback, while the second's feedback is nonlinear and depends on the contents of both shift registers.  The output is taken from the last stage of the second shift register. Different members of the \IZtwo\ family are generated by supplying the corresponding 22-bit initial conditions.}
\label{fig:gen}
\end{figure}

\paragraph{Length 2046: Binary Implementation.} An alternative means of implementing the MSB binary sequence is to decompose $Q(t)=U(t)+2V(t)$ (Figure~\ref{fig:gen}).  Thus, the desired output upon applying the MSB map to $Q(t)$ is just $V(t)$.  It can be shown that the sequence $\{U(t)\}$ by itself satisfies a linear recursion, while the recursion for $\{V(t+11)\}$ is nonlinear and involves symbols $\{V(t+i), U(t+i) \mid i=0,1,\cdots,10\}$.  Here again, all 210 codes share the two registers and their feedback, and a code is selected only by the 22 bits of initial conditions of the two registers. The precise recursions of both registers are given in Section~\ref{sec:iz2-regs}.

\begin{figure}[htb]
\centering
\begin{tikzpicture}[x=1cm, y=1cm, font=\footnotesize,
  klf/.style={draw, thick, rounded corners=2pt, minimum width=2.3cm, minimum height=0.62cm, align=center, inner sep=2pt},
  blk/.style={draw, rounded corners=2pt, align=center, inner sep=3pt},
  qs/.style={draw, minimum width=0.86cm, minimum height=0.5cm, inner sep=0pt, font=\scriptsize},
  mul/.style={circle, draw, inner sep=0pt, minimum size=0.42cm, font=\scriptsize},
  >=latex]
\foreach \r in {0,...,4} {
  \pgfmathsetmacro{\y}{-1.05*\r}
  \node[klf] (L\r) at (1.25, \y) {$\mathcal{K}$ LFSR $\r$};
  \node[blk] (m\r) at (3.35, \y) {MSB};
  \draw[->] (L\r.east) -- (m\r.west);
  \node[circle, fill, inner sep=0pt, minimum size=5pt] (k\r) at (6.2, -0.1-0.95*\r) {};
  \node[anchor=south west, font=\scriptsize, inner sep=1pt] at (k\r.north west) {$\r$};
  \draw (m\r.east) -- (k\r.west);
}
\draw[densely dashed, rounded corners=3pt] (-6.95, -0.40) rectangle (-0.75, -3.75);
\node[font=\scriptsize] at (-3.7, -0.66) {$\mathcal{K}$ LFSR: 11-stage shift register over $\Z_4$};
\foreach \n/\x/\g in {a/-4.6/2, b/-3.85/3, c/-2.15/1, d/-1.4/3} {
  \node[draw, minimum width=0.5cm, minimum height=0.5cm, inner sep=0pt] (z\n) at (\x, -1.62) {};
  \node[mul] (w\n) at (\x, -2.35) {$\g$};
  \draw[->] (z\n.south) -- (w\n.north);
  \draw (w\n.south) -- (\x, -2.95);
}
\node[font=\scriptsize, above=0pt] at (za.north) {$Q(t{+}10)$};
\node[font=\scriptsize, above=0pt] at (zd.north) {$Q(t)$};
\draw[->] (za) -- (zb); \draw[->] (zc) -- (zd);
\foreach \x in {-3.25,-3.0,-2.75} { \fill (\x, -1.62) circle (1.2pt); \fill (\x, -2.35) circle (1.2pt); }
\draw (-1.4, -2.95) -- (-5.17, -2.95);
\node[circle, draw, inner sep=1pt, minimum size=0.55cm] (sig) at (-5.45, -2.95) {$\Sigma$};
\draw[->] (sig.north) -- (-5.45, -1.62) -- (za.west);
\node[font=\scriptsize, anchor=east] at (-5.5, -2.0) {$Q(t{+}11)$};
\draw[->] (zd.east) -- (-0.75, -1.62);
\node[font=\scriptsize, align=center] at (-3.0, -3.42) {weights of~\eqref{eq:Q11K}; $\Sigma$: addition modulo 4};
\draw[densely dotted] (-0.75, -0.40) -- (L2.north west);
\draw[densely dotted] (-0.75, -3.75) -- (L2.south west);
\node[align=center, font=\scriptsize] at (1.25, 0.75) {11-stage $\Z_4$ registers};
\draw[densely dashed] (4.4, -2.1) ellipse (0.3cm and 2.55cm);
\node[align=center, font=\scriptsize] at (4.4, 0.75) {$\Z_4$-linear sequences};
\draw[thick, rounded corners=2pt] (5.6, 0.45) rectangle (7.9, -4.95);
\node[align=center, font=\scriptsize] at (6.75, 0.85) {CRT interleaving unit};
\node[circle, fill, inner sep=0pt, minimum size=6pt] (piv) at (7.35, -2.0) {};
\draw[->, thick] (piv) -- (k1.south east);
\draw[->, dash dot] (6.93, -1.50) arc[start angle=130, end angle=230, radius=0.65];
\node[font=\scriptsize, align=center] at (6.75, -4.4) {switch position\\ $r = t \bmod 5$};
\draw[->] (piv) -- (8.5, -2.0) node[right] {\IZten\ code};
\end{tikzpicture}
\caption{A quaternary, $\Z_4$-linear means of generating the \IZten\ codes. Shown in the middle are the five 11-stage linear feedback shift registers over $\Z_4$, each of which generates a sequence belonging to quaternary Family~$\mathcal{K}$.  The inset on the left shows one of the shift registers in detail. All $5$ shift registers implement identical recursions~\eqref{eq:Q11K}. The output of each of the $5$ shift registers is fed to the nonlinear MSB map. A rotary switch that cycles through the outputs of the $5$ shift registers in turn presents a simple means of implementing CRT-based interleaving.  By loading different initial conditions in the $5$ shift registers, we can generate different members of the family of 210 codes.}
\label{fig:impl10230-z4}
\end{figure}
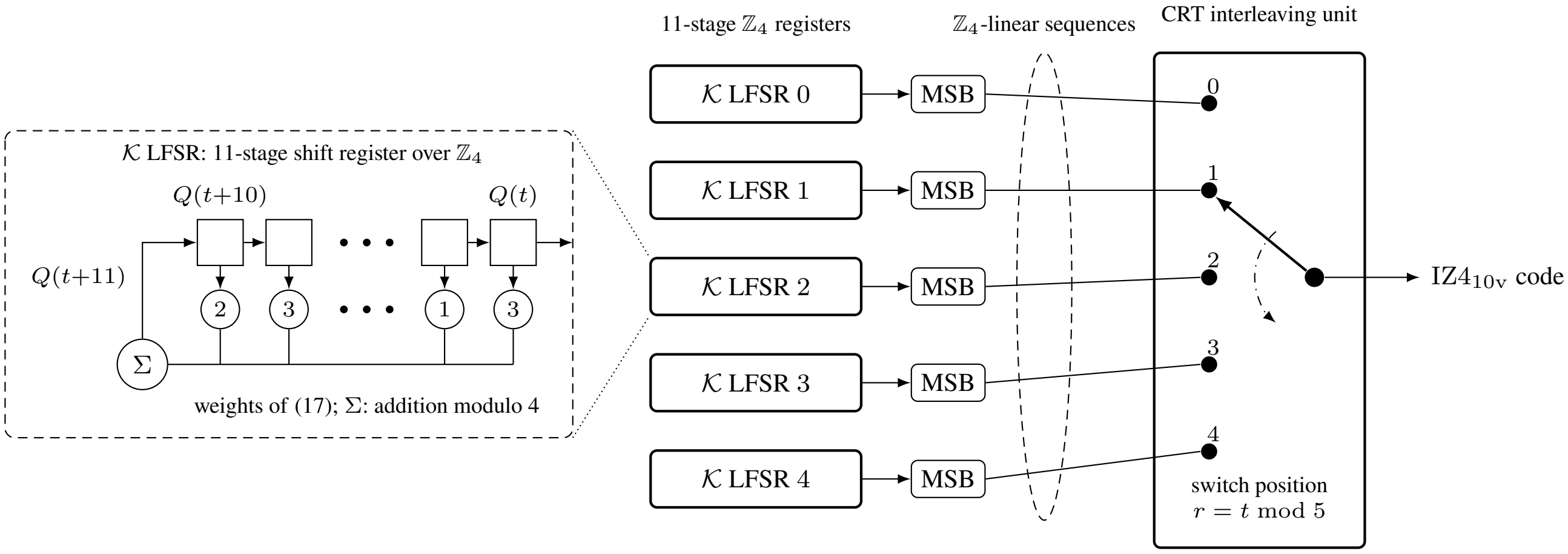

\paragraph{Length 10\,230: $\Z_4$-Linear Description.} Each spreading code in \IZten\ is derived through CRT-based interleaving of $5$ $\Z_4$-linear sequences (Figure~\ref{fig:impl10230-z4}).  Each of the constituent $\Z_4$-linear sequences can be generated in the same quaternary shift-register manner as the sequences in family \IZtwo\ are generated.  The five registers all implement the same recursion, namely the recursion~\eqref{eq:Q11K} of Section~\ref{sec:iz10-gen}.  CRT-based interleaving can be implemented by introducing a rotary switch that successively and cyclically steps through the outputs of the generators of the constituent $\Z_4$-linear sequences.

\begin{figure}[htb]
\centering
\begin{tikzpicture}[x=1cm, y=1cm, font=\footnotesize,
  reg/.style={draw, thick, minimum width=1.75cm, minimum height=0.6cm, inner sep=0pt},
  wide/.style={draw, thick, rounded corners=3pt, minimum width=9.0cm, minimum height=0.6cm, align=center},
  >=latex]
\def\xa{0}\def\xb{2.05}\def\xc{4.95}\def\xd{7.0}
\node[wide] (lin) at (3.5, 2.9) {Standalone 55-bit binary shift register with linear feedback};
\foreach \n/\x/\l in {a/\xa/{+54}, b/\xb/{+53}, c/\xc/{+1}, d/\xd/{}} { \node[reg] (u\n) at (\x, 1.8) {$R_0(t\l)$}; }
\draw[->] (ua) -- (ub); \draw[->] (uc) -- (ud);
\foreach \x in {3.25,3.5,3.75} { \fill (\x, 1.8) circle (1.6pt); }
\foreach \n in {a,b,c,d} { \draw[->] (u\n.north) -- (u\n.north |- lin.south); }
\draw[->] (lin.west) -- ++(-0.45,0) |- node[pos=0.25, left, font=\scriptsize] {$R_0(t{+}55)$} (ua.west);
\node[wide] (nl) at (3.5, 0.7) {Coupled 55-bit binary shift register with nonlinear feedback logic};
\foreach \n in {a,b,c,d} { \draw[->] (u\n.south) -- (u\n.south |- nl.north); }
\foreach \n/\x/\l in {a/\xa/{+54}, b/\xb/{+53}, c/\xc/{+1}, d/\xd/{}} { \node[reg] (v\n) at (\x, -0.4) {$R_1(t\l)$}; }
\draw[->] (va) -- (vb); \draw[->] (vc) -- (vd);
\foreach \x in {3.25,3.5,3.75} { \fill (\x, -0.4) circle (1.6pt); }
\foreach \n in {a,b,c,d} { \draw[->] (v\n.north) -- (v\n.north |- nl.south); }
\draw[->] (nl.west) -- ++(-0.45,0) |- node[pos=0.25, left, font=\scriptsize] {$R_1(t{+}55)$} (va.west);
\draw[->] (vd.east) -- ++(1.4,0) node[right] {\IZten\ code};
\end{tikzpicture}
\caption{A fully binary implementation of the \IZten\ code family.  There are two coupled 55-bit binary shift registers $R_0$ and $R_1$.  The first is a linear feedback shift register.  The second is a shift register whose feedback is a nonlinear function of the contents of both shift registers.  All 210 codes share the same feedback logic.  Different codes are generated by appropriately changing the initial conditions.}
\label{fig:impl10230-bin}
\end{figure}
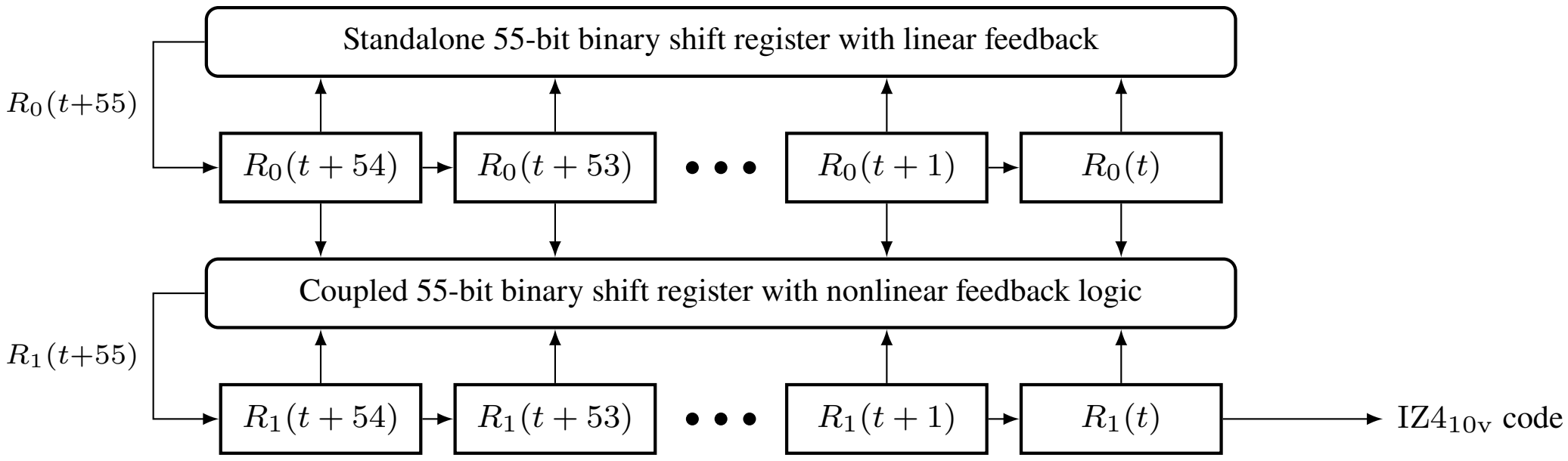

\paragraph{Length 10\,230: Binary Implementation.} The interleaved quaternary sequence can be shown to satisfy a single 55-stage recursion modulo~4 with shift-register taps placed at multiples of five chips, Equation~\eqref{eq:W55}.  Here no rotary switch is needed. Splitting each quaternary symbol into its two bits, as in the case of \IZtwo, leads to a fully binary implementation involving two $55$-bit shift registers (Figure~\ref{fig:impl10230-bin}).  The first satisfies a linear recursion.  The recursive feedback for the second shift register is nonlinear and is a function of the contents of both shift registers as was the case with the binary implementation of \IZtwo.  Once again, different codes differ only in their initial conditions.

\paragraph{Length 1500.} The \IZter\ codes are essentially truncated versions of sequences of the same kind as the \IZtwo\ codes and hence can be generated in the same way as the \IZtwo\ codes.  Thus Figures~\ref{fig:impl2046-z4} and~\ref{fig:gen} apply to their generation as well.  There are two differences. First, the feedback taps and weights are different since the two codes come from different primitive polynomials. The 11-stage $\Z_4$ recursion is given in Section~\ref{sec:tert-gen}. Similarly, the feedback of the two binary registers differs from that of \IZtwo. Second, each code is a 1500-chip truncation of a sequence of period 2046 (Section~\ref{sec:tert}), so the registers are reloaded with the initial state of the code at the start of every 1500-chip, 12~s frame. As with the other families, different members of the $210$-size family \IZter\ differ only in the initial conditions placed in the respective shift registers.

\subsection{Comparison with the AFS-210 Codes of Dafesh et al. (2026)}\label{sec:results-afs210}

\textcite{Dafesh2026} have proposed a new family of 210 codes of length 10\,230 for AFS-Q, selected by search from short-cycled Weil codes of prime length 10\,247. They report pooled even and odd statistics: a maximum cross-correlation of $-27.65$~dB, pooled cross-correlation percentiles of $-32.52$~dB (99\,\%) and $-30.71$~dB (99.9\,\%), and a maximum autocorrelation sidelobe of $-28.47$~dB. The corresponding values for \IZten\ are $-27.21$, $-32.03$, $-30.54$ and $-28.51$~dB (Table~\ref{tab:res-primary}), that is, within 0.5~dB in cross-correlation and equal in autocorrelation. The even correlation maxima, which apply whenever an interfering code does not change sign at a period boundary (for the 4-chip secondary code, at half of the boundaries), are not reported by \textcite{Dafesh2026}. For the \IZten\ family presented here, every even correlation is guaranteed to be at most 266 ($-31.7$~dB); to our knowledge, no such bound is known for short-cycled Weil codes. We note additionally that for coherent integration over the 8~ms intermediate code, the ideal periodic autocorrelation of the secondary code reduces every correlation to a combination of the two partial correlations of the primary code, in which even correlation always enters with at least the weight with which odd correlation enters\ifextended{} (Appendix~\ref{app:8ms})\fi. Taking the worst case over all relative phases of the secondary and tertiary codes, \IZten\ improves on the LSIS codes in this measure by 0.42~dB in autocorrelation ($-29.27$ against $-28.85$~dB) and by 1.62~dB in cross-correlation ($-28.16$ against $-26.54$~dB).  The corresponding figures are not available in the case of \textcite{Dafesh2026}.

\section{The Proposed Code Families}\label{sec:families}

The description in this section relies upon notation such as the symbols $\xi$, $T$ and $\tr$ and the hyperplane $H$, which are introduced in the appendices.

\subsection{\IZtwo\ (Length 2046)}\label{sec:iz2}\label{sec:iz2-regs}\label{sec:iz2-codes}\label{sec:iz2-props}

The $210$ codes comprising \IZtwo\ are drawn from the $1024$ sequences of the parent family \PIZtwo, each identified by a label $x \in \{0,1\}$ and a 10-bit parameter $y = (b_0,\dots,b_9)$ (see Appendix~\ref{app:iz2-gen}). Exactly 512 of the 1024 are balanced, namely those with parameters $(b_i)$ satisfying
\begin{equation}\label{eq:balance}
b_0 \oplus b_5 \oplus b_7 \oplus b_8 \oplus b_9 = 1.
\end{equation}
When the parameter $y$ satisfies this condition, then the balance is 2 when $x = 0$ and 0 when $x = 1$.  The remaining sequences have balance 62, 64 or 66 (Appendix~\ref{app:iz2-bal}). A subset of 210 balanced sequences, together with a cyclic shift of each, was selected by a computer search that takes into account odd auto- and cross-correlation, the Galileo selection criteria and cross-correlation with the LSIS codes. Every even auto- and cross-correlation of \PIZtwo, other than the autocorrelation peak, takes one of the nine values
\begin{equation}\label{eq:spectrum}
0,\ \pm 2,\ \pm 62,\ \pm 64,\ \pm 66
\end{equation}
(Appendix~\ref{app:iz2-bin}). This also holds for the 210 codes of Family \IZtwo, since cyclic shifts do not affect even correlations.

\paragraph{Background.} 
\textcite{BoztasHammonsKumar1992} introduced quaternary Families~$\calA$ and~$\mathcal{B}$, having periods $2^m-1$ and $2(2^m-1)$ respectively. \textcite{BoztasKumar1994} introduced the MSB map as a means of obtaining binary sequences from quaternary ones.  The MSB images of the sequences of Family~$\calA$, for $m$ odd, form a binary family with the same size and correlation as the Gold family but having larger linear span. \textcite{UdayaSiddiqi1996} applied the MSB map to interleaved sequences $T(a\beta^t)$ of period $2(2^m-1)$. For $\beta = \xi(1+2\theta)$ with $\tr(\theta) = 1$, the form used here (Appendix~\ref{app:iz2-gen}), and for $\beta = 3\xi$, they obtained families of $2^{m-1}+1 = 513$ binary sequences of period 2046 whose nontrivial correlations take the values $-2$, $62$ and $-66$. These families, however, are not balanced. \textcite{TangUdaya2007} subsequently doubled the size of the quaternary families to obtain Family~$\calD$, and \textcite{TangUdayaFan2007} doubled the binary $\beta = 3\xi$ family to the 1024 generalized binary Udaya--Siddiqi sequences, whose nontrivial correlations take the nine values~\eqref{eq:spectrum}. The family \PIZtwo\ introduced here is the MSB
image of Family~$\calD$ and represents the
corresponding doubling of the
$\beta = \xi(1+2\theta)$ family of
\textcite{UdayaSiddiqi1996}. It also has 1024
sequences and the same nine correlation values,
and its 512 balanced members are identified by
the linear condition~\eqref{eq:balance}.

\paragraph{Generation.} The sequences of \PIZtwo\ are the most significant bits of the quaternary sequences $Q_{x,y}(t) = x\,3^t + T\bigl((1+2y)\beta^t\bigr)$ of Family~$\calD$~\eqref{eq:famD}. All of these satisfy the linear recursion whose characteristic polynomial is $(x+1)\,m_\beta(x)$ (Appendix~\ref{app:iz2-impl}), namely
\begin{equation}\label{eq:Q11}
Q(t+11) = Q(t+10) + Q(t+9) + 2Q(t+8) + Q(t+7) + Q(t+6) + Q(t+5) + 2Q(t+4) + Q(t+1) + Q(t) \pmod 4 .
\end{equation}
This is implemented by the quaternary register of Figure~\ref{fig:impl2046-z4} and the code is the most significant bit of $Q(t)$. Writing $Q(t) = U(t) + 2V(t)$ leads to a pair of binary recursions for $U(t)$ and $V(t)$ (see Figure~\ref{fig:gen}):
\begin{equation}\label{eq:U11}
U(t+11) = U(t+10) \oplus U(t+9) \oplus U(t+7) \oplus U(t+6) \oplus U(t+5) \oplus U(t+1) \oplus U(t),
\end{equation}
\begin{multline}\label{eq:V11}
V(t+11) = V(t+10) \oplus V(t+9) \oplus V(t+7) \oplus V(t+6) \oplus V(t+5) \oplus V(t+1) \oplus V(t) \\
\oplus U(t+8) \oplus U(t+4) \oplus \sigma_2\big(U(t+10), U(t+9), U(t+7), U(t+6), U(t+5), U(t+1), U(t)\big),
\end{multline}
where $\sigma_2$ denotes the second elementary symmetric function, computed modulo 2, given by
\begin{equation}
    \sigma_2(z_1,\dots,z_k) = \sum_{1 \le i < j \le k} z_i z_j \pmod 2.
\end{equation}
The desired code is precisely $V(t)$. Different spreading codes correspond to differing initial states $\big(Q_{x,y}(-S), \dots, Q_{x,y}(10-S)\big)$.  Here indices are computed modulo 2046, and $S$ denotes a specific cyclic shift of the code.

\subsection{\IZten\ (Length 10\,230)}\label{sec:iz10}

\paragraph{CRT Interleaving.}\label{sec:iz10-crt} Interleaving $q$ sequences of period $p$, with $p$ and $q$ coprime, using the CRT produces one sequence of period $pq$.   If the $q$ sequences are arranged so as to form a $(p \times q)$ array, then the $t$th bit of the interleaved sequence is precisely the $(\ell,j)$th entry in the array where $\ell= t \pmod{p}$ and $j=t \pmod{q}$.  Figure~\ref{fig:crt} presents an example where $q=5$ and $p=4$. In the case of the \IZten\ code, $q = 5$ binary constituent sequences of period $p = 2046$ are interleaved using the CRT.
It is straightforward to show that the correlation of two interleaved codes is the sum of five constituent-sequence correlations, and each of these correlations is at most 66 in magnitude, apart from terms $\pm 2046$ that arise when identical columns are aligned.

\begin{figure}[htb]
\centering
\begin{tikzpicture}[x=1cm, y=1cm, font=\small,
  cl/.style={draw, minimum width=0.85cm, minimum height=0.5cm, inner sep=0pt}, >=latex]
\node[cl] at (0.00,-0.00) {$a(0)$};
\node[cl] at (0.85,-0.00) {$b(0)$};
\node[cl] at (1.70,-0.00) {$c(0)$};
\node[cl] at (2.55,-0.00) {$d(0)$};
\node[cl] at (3.40,-0.00) {$e(0)$};
\node[cl] at (0.00,-0.50) {$a(1)$};
\node[cl] at (0.85,-0.50) {$b(1)$};
\node[cl] at (1.70,-0.50) {$c(1)$};
\node[cl] at (2.55,-0.50) {$d(1)$};
\node[cl] at (3.40,-0.50) {$e(1)$};
\node[cl] at (0.00,-1.00) {$a(2)$};
\node[cl] at (0.85,-1.00) {$b(2)$};
\node[cl] at (1.70,-1.00) {$c(2)$};
\node[cl] at (2.55,-1.00) {$d(2)$};
\node[cl] at (3.40,-1.00) {$e(2)$};
\node[cl] at (0.00,-1.50) {$a(3)$};
\node[cl] at (0.85,-1.50) {$b(3)$};
\node[cl] at (1.70,-1.50) {$c(3)$};
\node[cl] at (2.55,-1.50) {$d(3)$};
\node[cl] at (3.40,-1.50) {$e(3)$};
\node[cl,fill=blue!18] at (5.85,-0.00) {0};
\node[cl,fill=violet!18] at (6.70,-0.00) {16};
\node[cl,fill=red!16] at (7.55,-0.00) {12};
\node[cl,fill=green!20] at (8.40,-0.00) {8};
\node[cl,fill=orange!28] at (9.25,-0.00) {4};
\node[cl,fill=orange!28] at (5.85,-0.50) {5};
\node[cl,fill=blue!18] at (6.70,-0.50) {1};
\node[cl,fill=violet!18] at (7.55,-0.50) {17};
\node[cl,fill=red!16] at (8.40,-0.50) {13};
\node[cl,fill=green!20] at (9.25,-0.50) {9};
\node[cl,fill=green!20] at (5.85,-1.00) {10};
\node[cl,fill=orange!28] at (6.70,-1.00) {6};
\node[cl,fill=blue!18] at (7.55,-1.00) {2};
\node[cl,fill=violet!18] at (8.40,-1.00) {18};
\node[cl,fill=red!16] at (9.25,-1.00) {14};
\node[cl,fill=red!16] at (5.85,-1.50) {15};
\node[cl,fill=green!20] at (6.70,-1.50) {11};
\node[cl,fill=orange!28] at (7.55,-1.50) {7};
\node[cl,fill=blue!18] at (8.40,-1.50) {3};
\node[cl,fill=violet!18] at (9.25,-1.50) {19};
\node[font=\small\bfseries] at (1.700, 0.65) {Read in along columns};
\node[font=\small\bfseries] at (7.550, 0.65) {Read out along wrapped diagonals};
\draw[->, thick] (4.00,-0.75) -- (5.25,-0.75);
\end{tikzpicture}
\caption{CRT interleaving of $q=5$ sequences $a, b, c, d, e$, each of period $p=4$, into one sequence of period 20. On the left, the five sequences appear as columns. On the right, each entry shows the time $t$ at which it is read out. CRT-based interleaving results in wrap-around diagonal readout.}
\label{fig:crt}
\end{figure}

\paragraph{Constituent Sequences.}\label{sec:iz10-cons} The constituent binary sequences that are interleaved to generate the interleaved spreading codes that make up Family \IZten\ are the MSBs of the quaternary sequences $x\,3^{\ell} + T\bigl((1+2y)(3\xi)^{\ell}\bigr)$.  These form quaternary Family~$\mathcal{K}$ \parencite[see][]{KumarDharmappaMishra2024}.  The resulting MSB binary sequences $K_{x,y}(\ell)$, $x \in \{0,1\}$, $y \in H$, are precisely the 1024 sequences of the constituent family \CIZten\ (Appendix~\ref{app:iz10-cons}), and the five constituents of each interleaved code are drawn from this family. A constituent sequence is balanced if $\tr(y) = x$ and unbalanced otherwise. The constituent family \CIZten\ coincides, up to complementation of the sequences with parameter $x = 1$, with the generalized binary Udaya--Siddiqi family \parencite[Definition~4 with $e = 1$]{TangUdayaFan2007}.

\paragraph{Sequence Construction Through Code Selection.}\label{sec:iz10-build} Each code uses three distinct constituent sequences, and of the three, two of them are each used twice, in the columnar pattern $(A, A, B, B, C)$ where by $A,B,C$ we mean the constituent sequences having parameter sets given respectively by
\[
A = (x, y_A),\quad B = (x, y_B),\quad C = (x, y_C), \qquad \text{ with } \ \ \ y_B = y_A + \delta.
\]
The parameter $x$ is the same across $A,B,C$. All parameters $y_A,y_B,y_C$ lie in $H$, and the same $\delta$ is employed for every code (see Appendix~\ref{app:iz10-cons}).  The constituent sequence associated with parameter set $C$ is selected to be balanced, as this is needed to ensure balance.   There is no sharing of constituent sequences across interleaved codes in this design. Since $\tr(\delta) = 1$, exactly one of $A$ and $B$ is unbalanced. The $t$-th term of the unshifted code (i.e., prior to shifting to optimize odd-correlation values) is given by
\begin{equation}\label{eq:J10}
J(t) = K_{c_j}(t \bmod 2046) \oplus \epsilon_j, \qquad j = t \bmod 5,
\end{equation}
where $c_0,\dots,c_4$ are the respective parameter sets $A, A, B, B, C$.  The binary symbols $\epsilon_0,\dots,\epsilon_4$ identify column flips (complements). The column flips are introduced for two reasons.  The first is to prevent large autocorrelation values from arising when the shift parameter $\tau$ is a nonzero multiple of $2046$.  This can happen since we are repeating sequences that are being interleaved. The second is to ensure that symbol balance belongs to the set $\{0,2\}$.  The transmitted code $J$ is additionally cyclically shifted by a shift $S$ with $S$ chosen to optimize odd-correlation values.

It can be verified that both low-correlation magnitudes and low values of symbol balance can be attained using the following flip pattern, which satisfies the condition of Theorem~\ref{thm:iz10} (Appendix~\ref{app:iz10}).  As noted above, in each code, exactly one of the two repeated constituents $A$ and $B$ is unbalanced, while the other, as well as the constituent sequence $C$, is balanced. In all 210 codes, the two copies of the unbalanced constituent are flipped oppositely, so that their large balances, of magnitude up to $66$, cancel. The two copies of the balanced constituent are flipped equally. When $x = 0$, each balanced constituent has balance $-2$; both copies are flipped and $C$ is not, so that the code has balance $2 + 2 - 2 = 2$. When $x = 1$, each balanced constituent has balance $0$, and so does the code. Since exactly one of the two repeated pairs is flipped oppositely, $\epsilon_0 \oplus \epsilon_1 \oplus \epsilon_2 \oplus \epsilon_3 = 1$, as Theorem~\ref{thm:iz10} requires.  This latter requirement ensures that repeated sequences do not result in autocorrelation values on the order of $2046$.

Only 512 constituents are balanced and each generated interleaved spreading code uses two of them, so at most 256 interleaved spreading codes can be constructed.  This bound is attained (Appendix~\ref{app:iz10-size}) here. The 256 codes form the parent family \PIZten. The 210 codes, their remaining flips and their shifts were chosen by a computer search to lower the odd correlation values and the tail of the pooled correlation distribution.

\paragraph{Balance and Correlation.}\label{sec:iz10-props} Every interleaved code has symbol balance 0 or 2. Every even auto- and cross-correlation of the 210 codes, apart from the autocorrelation peak, has magnitude at most $4 \cdot 66 + 2 = 266$, or $-31.7$~dB (Theorem~\ref{thm:iz10}).

\paragraph{Generation.}\label{sec:iz10-gen} Each constituent sequence is the MSB of a sequence of quaternary Family~$\mathcal{K}$, and every such sequence satisfies the 11-stage recursion having characteristic polynomial $(x+1)\,m_\beta(x)$, $\beta = 3\xi$ (Appendix~\ref{app:iz10-impl}),
\begin{equation}\label{eq:Q11K}
Q(\ell+11) = 2Q(\ell+10) + 3Q(\ell+9) + 2Q(\ell+8) + 3Q(\ell+6) + Q(\ell+5) + 3Q(\ell+3) + Q(\ell+2) + Q(\ell+1) + 3Q(\ell) \pmod 4 .
\end{equation}
Setting $Q = U + 2V$ and using the recursion for $Q(\ell)$ above, we can derive the following two binary recursions for $U(\ell), V(\ell)$ respectively:
\begin{equation}\label{eq:U11K}
U(\ell+11) = U(\ell+9) \oplus U(\ell+6) \oplus U(\ell+5) \oplus U(\ell+3) \oplus U(\ell+2) \oplus U(\ell+1) \oplus U(\ell),
\end{equation}
\begin{multline}\label{eq:V11K}
V(\ell+11) = V(\ell+9) \oplus V(\ell+6) \oplus V(\ell+5) \oplus V(\ell+3) \oplus V(\ell+2) \oplus V(\ell+1) \oplus V(\ell) \\
\oplus U(\ell+10) \oplus U(\ell+9) \oplus U(\ell+8) \oplus U(\ell+6) \oplus U(\ell+3) \oplus U(\ell) \\ \oplus \sigma_2\bigl(U(\ell+9), U(\ell+6), U(\ell+5), U(\ell+3), U(\ell+2), U(\ell+1), U(\ell)\bigr).
\end{multline}
In the generator of Figure~\ref{fig:impl10230-z4}, register $r$ is selected by the rotary switch at time $t \equiv r \pmod 5$, thereby selecting constituent sequence $c_j$, $j = (r - S) \bmod 5$.  This sequence is complemented when $\epsilon_j = 1$. Complementing adds 2 to every quaternary symbol, which leaves the linear recursion in \eqref{eq:Q11K} satisfied. The initial state of the linear recursion is given by
\begin{equation}\label{eq:init10}
Q_r(i) = Q^{(j)}\bigl((i - S) \bmod 2046\bigr) + 2\epsilon_j \pmod 4, \qquad i = 0, 1, \dots, 10,
\end{equation}
where $Q^{(j)}$ is the quaternary sequence whose most significant bit is $c_j$.
An alternative implementation uses the fact that the interleaved quaternary sequence $W(t)$, whose most significant bit is $J(t)$, satisfies a single 55-stage recursion with taps at multiples of five chips \parencite[Sec.~X]{KumarDharmappaMishra2024},
\begin{multline}\label{eq:W55}
W(t+55) = 3W(t+50) + 2W(t+40) + 2W(t+35) + 2W(t+30) + W(t+25) \\
+ 2W(t+20) + 3W(t+15) + 3W(t+10) + 2W(t+5) + 3W(t) \pmod 4 .
\end{multline}
Let $W(t)=R_0(t)+2R_1(t)$ be the binary decomposition of the quaternary sequence $W(t)$. The recursion in \eqref{eq:W55} can be used to derive binary recursions for sequences $R_0(t)$ and $R_1(t)$ and Figure~\ref{fig:impl10230-bin} shows the corresponding implementation.

\subsection{\IZter\ (Length 1500)}\label{sec:tert}\label{sec:tert-gen}

Since no $\Z_4$ family can directly achieve length 1500, each \IZter\ code is chosen to be a 1500-chip window of a $\Z_4$-linear sequence of period 2046 of the kind employed in the \IZtwo\ design. These full-period sequences $v_{x,y}$ form the parent family \PIZter\ of 1024 sequences (Appendix~\ref{app:tert}).  A tertiary code is a truncation given by
\begin{equation}\label{eq:tcode}
\mathrm{code}(j) = v_{x,y}(t_0 + j), \qquad j = 0, 1, \dots, 1499,
\end{equation}
and this truncated version is repeated every 1500 chips.

\paragraph{Selection.}\label{sec:tert-sel} Since even correlation properties are not preserved under truncation, the 210 codes were chosen by a numerical search over the $2 \times 512 \times 2046$ possible windows. The selection criteria were perfectly balanced windows, low EACR and ECCR and low even partial-period auto- and cross-correlation for partial-period lengths $W = 50$ and $W = 100$.

\paragraph{Generation.} The full-period sequences satisfy the recursion with characteristic polynomial $(x+1)\,m_\beta(x)$ for the \IZter\ design (Appendix~\ref{app:tert}),
\begin{multline}\label{eq:Q11T}
Q(t+11) = 2Q(t+10) + 2Q(t+9) + Q(t+8) + 3Q(t+7) + 2Q(t+6) \\ + Q(t+5) + 2Q(t+4) + 2Q(t+3) + 3Q(t+2) + Q(t) \pmod 4 .
\end{multline}
Setting $Q = U + 2V$, one can convert the quaternary linear recursion given above to a pair of binary recursions involving $U(t)$ and $V(t)$ as shown below:
\begin{equation}\label{eq:U11T}
U(t+11) = U(t+8) \oplus U(t+7) \oplus U(t+5) \oplus U(t+2) \oplus U(t),
\end{equation}
\begin{multline}\label{eq:V11T}
V(t+11) = V(t+8) \oplus V(t+7) \oplus V(t+5) \oplus V(t+2) \oplus V(t) \\
\oplus U(t+10) \oplus U(t+9) \oplus U(t+7) \oplus U(t+6) \oplus U(t+4) \oplus U(t+3) \oplus U(t+2) \\ \oplus \sigma_2\bigl(U(t+8), U(t+7), U(t+5), U(t+2), U(t)\bigr).
\end{multline}
The register is loaded with $Q_{x,y}(t_0), \dots, Q_{x,y}(t_0+10)$ and reloaded with them at the start of every 12~s frame.

\section{Conclusions}\label{sec:concl}

We have presented three families of binary spreading codes for the LunaNet AFS, one for each of the code lengths specified in the LSIS recommended standard: \IZtwo\ for the 2046-chip AFS-I primary code, \IZten\ for the 10\,230-chip AFS-Q primary code, and \IZter\ for the 1500-chip tertiary code. All three are derived from $\Z_4$-linear sequences, that is, from the most significant bits of linear sequences over $\Z_4$.

For the two primary codes, symbol balance and even correlation are guaranteed by the algebraic nature of the construction (maximum balance 2, against 66 for the short-cycled Gold codes). Low values of odd correlation were achieved through computer-based optimization.  Every even auto- and cross-correlation of \IZtwo\ is at most 66 in magnitude ($-29.8$~dB).  The interleaved construction \IZten\ keeps every even correlation magnitude $\leq 266$ ($-31.7$~dB).  Compared with the LSIS codes, every maximum correlation measure, even and odd, auto- and cross-, is lower by up to 10.2~dB at length 2046 and 4.5~dB at length 10\,230.  The new IZ4 codes also have the better Galileo selection-criterion score and are comparable or better in the pooled correlation percentiles. The tertiary codes, which are windows of $\Z_4$-linear sequences selected by search, improve on the LSIS tertiary codes in every full-period and partial-period correlation measure considered.

All three families are simply generated using binary shift registers.

\section*{Acknowledgments}
This work was carried out as part of an Indian Institute of Science-Indian Space Research Organisation (IISc-ISRO) collaborative project funded by the Space Applications Centre, ISRO.

The authors are grateful to Dr. Ch.V.N Rao, Director, Space Applications Centre, ISRO, Shri M. R. Raghavendra, Director ISTRAC, ISRO and Prof. Govindan Rangarajan, Director IISc,  for their encouragement, guidance and for supporting this work throughout.

\section*{Conflict of Interest}
The authors are the named inventors on Indian Patent No.~383\,332, ``Method and system for generating spreading codes based on interleaved $\mathbb{Z}_4$-linear sequences for navigation systems,'' granted November 30, 2021, and held by the Indian Institute of Science and the Indian Space Research Organisation; the patent relates to the interleaved $\mathbb{Z}_4$-linear (IZ4) construction underlying the codes presented here. The authors declare no other conflicts of interest.

\section*{Use of AI Tools}

The AI tool Claude was used to help with odd-correlation optimization as well as to assist in the writing, particularly in terms of formatting including tables. Even correlation and balance are guaranteed by the algebraic nature of the construction.  This construction is due to the authors and it builds upon and is along the lines of prior work by the authors.  The performance of the spreading codes generated was checked by a computer program written manually by the co-authors.

\section*{Conference Presentation}

Preliminary results of this work were presented at the 20th Meeting of the {\em International Committee on Global Navigation Satellite Systems (ICG-20)}, held in Goa, India, in October 2026 \parencite{KumarMishraDharmappaICG2026}.

\printbibliography[title=References]

\appendix
\appendixsectrue

\section{Galileo Spreading-Code Selection Criteria}\label{app:galileo}

We evaluate the Galileo spreading-code selection criteria of \textcite{Soualle2005} at zero Doppler. Given a family of $M$ codes of length $L$, let $\rho^{(e)}_{a,b}(\tau)$ and $\rho^{(o)}_{a,b}(\tau)$ be, respectively, the magnitudes of the even and odd correlations~\eqref{eq:even-def} and~\eqref{eq:odd-def}, normalized by $L$. Let $\Phi = \sqrt{(M-1)/(ML-1)}$ be the normalized Welch bound and let $[x]_+ = \max(x,0)$. Then for a given pair $a,b$ of sequences, each criterion is the average of the corresponding even and odd quantities:
\begin{align}
\mathrm{MEWSD}_{a,b} &= \frac12 \sum_{\tau} \bigl[\rho^{(e)}_{a,b}(\tau)-\Phi\bigr]_+^{2} + \frac12 \sum_{\tau} \bigl[\rho^{(o)}_{a,b}(\tau)-\Phi\bigr]_+^{2}, \\
\mathrm{MF}_{a,b} &= \frac12 \sum_{\tau} \rho^{(e)}_{a,b}(\tau)^{2} + \frac12 \sum_{\tau} \rho^{(o)}_{a,b}(\tau)^{2}.
\end{align}
In the multipath (MP) case, with respect to
the MEWSD measure, we restrict attention to
the case $a = b$ and $\tau \neq 0$. In the
case of multipath and the MF measure, we
again take $a = b$, and the shift $\tau$ is
restricted to the small shifts
$\tau \in \{1,2,L-2,L-1\}$.
This latter restriction comes about because multipath delays of interest are estimated to be within about two chips of the direct path.  In the case of cross-talk (CT) (or interference), we have $a \neq b$ and consider all cyclic shifts $\tau$.  With $A_k$ the magnitude of the $L$-point DFT of the signed code, ELW is defined by
\begin{equation*}
\mathrm{ELW} = 10\log_{10}\bigl(\tfrac1L \sum_{A_k>\sqrt L} (A_k-\sqrt L)^2\bigr).
\end{equation*}
We then average over the $M$ codes for the MP and ELW measures, and over the $M(M-1)$ ordered pairs for CT, to obtain the five criteria for family $i$.  We denote them by $\psi_{i,j}$, $j = 1,\dots,5$, for $\mathrm{AMEWSD}^{\mathrm{MP}}$, $\mathrm{AMEWSD}^{\mathrm{CT}}$, $\mathrm{AMF}^{\mathrm{MP}}$, $\mathrm{AMF}^{\mathrm{CT}}$ and $\mathrm{AELW}$ respectively. With respect to each measure, a lower quantity is more desirable.   If $\overline{\psi}_j$ denotes the mean of criterion $j$ over the $K$ families compared, the GSC score of family $i$ is then given by
\begin{equation}
R_i = 100\% \times \sum_{j=1}^{5} w_j\,\frac{\psi_{i,j} - \overline{\psi}_j}{\overline{\psi}_j}, \qquad w_j = \tfrac15.
\end{equation}
A score $R_i < 0$ means that family $i$ is better than the common reference. Here $K = 2$, so $R_1 = -R_2$.

\section{Galois Rings and the MSB Map}\label{app:gr}\label{app:q2b}

This appendix presents background on Galois rings that will be made use of in Appendices~\ref{app:iz2}--\ref{app:tert}. Proofs and examples can be found in \textcite[App.~A]{KumarDharmappaMishra2024}.  We write $\xi$, $\GR(4,m)$ and $T$ in place of the respective notation $\beta$, $R_{4^m}$ and $T_m$ employed in \textcite[App.~A]{KumarDharmappaMishra2024}.  We will use a bar to denote reduction modulo~2.

\paragraph{The Galois Ring.}\label{app:gr-ring} Let $f(x)$ be a primitive binary polynomial of degree $m$ with root $\alpha \in \F_{2^m}$ of order $n = 2^m - 1$. Its Graeffe lift $F(x)$, i.e., the polynomial derived by using Graeffe's root-squaring method is given by
\begin{equation}\label{eq:graeffe}
F(x^2) = (-1)^m f(x)\, f(-x) \pmod 4 .
\end{equation}
The polynomial $F(x)$ is monic of degree $m$ over $\Z_4$ and satisfies $\bar F = f$.  The Galois ring $\GR(4,m)$ can be described by $\GR(4,m) = \Z_4[\xi]$ with $\xi$ satisfying $F(\xi) = 0$. The element $\xi$ has order $n$ and $\bar\xi = \alpha$. The elements of the Teichm\"uller set $\mathcal{T} = \{0, 1, \xi, \dots, \xi^{n-1}\}$ are in one-one correspondence with the elements of $\F_{2^m}$, and every element $z \in \GR(4,m)$ has a unique expansion of the form $z = a + 2b$, with $a, b \in \mathcal{T}$. It is meaningful to speak of the element $2y$ in $\GR(4,m)$, for $y \in \F_{2^m}$ since only the value of $y$ modulo $2$ is relevant here.  %
The addition of two elements in $\mathcal{T}$ is given by
\begin{equation}\label{eq:teichadd}
a_1 + a_2 = a + 2\sqrt{a_1 a_2}, \qquad a \in \mathcal{T},\quad \bar a = \bar a_1 + \bar a_2 .
\end{equation}

\paragraph{The Trace Function.}\label{app:gr-trace} Let $\phi_F$ be the Frobenius automorphism given by $\phi_F(a + 2b) = a^2 + 2b^2$. Then the trace $T(z)$ given by $T(z) = \sum_{i=0}^{m-1} \phi_F^i(z)$ is $\Z_4$-linear and reduces modulo~2 to the binary trace function, i.e., $\overline{T(z)} = \tr(\bar z)$.  The quaternary trace function also satisfies:
\begin{equation}\label{eq:T2y}
T(2y\,z) = 2\tr(y\,\bar z), \qquad y \in \F_{2^m} .
\end{equation}

\paragraph{Shift Registers.}\label{app:gr-seq} The sequence $T(\lambda\beta^t)$, $\lambda, \beta \in \GR(4,m)$, satisfies the linear recursion over $\Z_4$ whose characteristic polynomial is the minimal polynomial of $\beta$.  In general, the sum of two sequences satisfies the recursion associated with the product of their characteristic polynomials.  The sequence $x\,3^t$ satisfies $s(t+1) = -s(t)$, and has associated characteristic polynomial $x + 1$. Thus, adding $x\,3^t$ to a sequence having characteristic polynomial $g(x)$ means that their sum satisfies the recurrence associated to $(x+1)g(x)$. This explains the presence of $11$-stage shift registers rather than $10$-stage in the registers of Section~\ref{sec:results-impl}.

\paragraph{An Exponential Sum.}\label{app:gr-sum} The correlations of all the sequences in this paper are determined by the values of the exponential sums $\Gamma(z) = \sum_{w \in \mathcal{T}} \imath^{\,T(z w)}$, $\imath = \sqrt{-1}$. A closed-form expression for this exponential sum is known and given below. This is central to several of our results.

\begin{theorem}[{\cite[Lemmas~3 and~4]{YangHellesethKumarShanbhag1996}}]\label{thm:gamma}
Let $m = 2k$, and let $\omega_1, \omega_2 \in \mathcal{T}$ with $\omega_1 \neq 0$. Then $\Gamma(\omega_1 + 2\omega_2) = -2^k\, \imath^{\,k - T(\gamma)}$ with $\gamma = \omega_2/\omega_1$; in particular $|\Gamma| = 2^{k} = 32$ for $m = 10$.
\end{theorem}

\paragraph{Mapping From Quaternary to Binary.}\label{app:q2b-corr} For $Q = u + 2v \in \Z_4$, we have that
\begin{equation}\label{eq:msb-sym}
(-1)^{v} = \Re\bigl((1-\imath)\,\imath^{Q}\bigr) = \tfrac{1-\imath}{2}\,\imath^{Q} + \tfrac{1+\imath}{2}\,\imath^{-Q}.
\end{equation}
It follows that the balance of the binary, MSB sequence $v(t)$ of $Q(t)$ is given by
\begin{equation}\label{eq:q2b-bal}
\textstyle\sum_{t} (-1)^{v(t)} = \Re\,\sigma + \Im\,\sigma, \qquad \text{ where } \ \sigma = \sum_t \imath^{Q(t)} .
\end{equation}
Given two sequences $Q_1(t)$, $Q_2(t)$ having MSB sequences $v_1(t)$, $v_2(t)$, their quaternary correlation is given by $\phi(\tau) = \sum_{t} C_1(t+\tau)\, C_2^{*}(t)$ where $C_j(t) = \imath^{Q_j(t)}$.  We define the quantity  $\Delta(\tau) = \sum_{t} C_1(t+\tau)\, C_2(t)$ to be the \emph{anti-correlation} of the two sequences. \ifextended We then have the following lemma.\else The following lemma is straightforward to verify.\fi
\begin{lemma}\label{lem:q2b}
$\rho(\tau) = \sum_{t} (-1)^{v_1(t+\tau) + v_2(t)} = \Re\,\phi(\tau) + \Im\,\Delta(\tau)$.
\end{lemma}
\ifextended
\begin{proof}
By~\eqref{eq:msb-sym}, each factor $(-1)^{v_j}$ equals $\kappa^{*} C_j + \kappa\, C_j^{*}$, where $\kappa = \tfrac{1+\imath}{2}$. Multiplying the two factors and summing over $t$,
\[
\rho(\tau) = (\kappa^{*})^2\,\Delta(\tau) + |\kappa|^2\bigl(\phi(\tau) + \phi^{*}(\tau)\bigr) + \kappa^2\,\Delta^{*}(\tau) .
\]
Since $|\kappa|^2 = \tfrac12$ and $\kappa^2 = \imath/2 = -(\kappa^{*})^2$, the middle term is $\Re\,\phi(\tau)$ and the outer terms give $\tfrac{\imath}{2}\bigl(\Delta^{*}(\tau) - \Delta(\tau)\bigr) = \Im\,\Delta(\tau)$.
\end{proof}
For the sequences of this paper, the anti-correlation is itself a quaternary correlation. Since $-(1 + 2y) = 1 + 2(y + 1)$ in $\GR(4,m)$, conjugating $\imath^{T((1+2y)\beta^t)}$ amounts to replacing $y$ by $y + 1$, and, for sequences with the term $x\,3^t$, $x$ by $3x$.

\paragraph{From a $\Z_4$ Recursion to Binary Recursions.}\label{app:gr-bin} Let $Q(t) = U(t) + 2V(t)$, $U(t), V(t) \in \{0,1\}$, satisfy a linear recursion $Q(t+11) = \sum_{i=0}^{10} g_i\,Q(t+i) \pmod 4$, and let $O$ be the set of taps $i$ with $g_i$ odd. A term with $g_i = 1$ contributes $U(t+i) + 2V(t+i)$; a term with $g_i = 3$ contributes $-Q(t+i) = U(t+i) + 2\bigl(U(t+i) + V(t+i)\bigr)$; and a term with $g_i = 2$ contributes $2U(t+i)$. The least significant bits $U(t+i)$, $i \in O$, add up to an integer $s$, and $s \bmod 4 = (s \bmod 2) + 2\,\sigma_2$, where $\sigma_2 = \binom{s}{2} \bmod 2$ is the second elementary symmetric function, modulo~2, of these bits. Hence
\[
U(t+11) = \bigoplus_{i \in O} U(t+i), \qquad
V(t+11) = \bigoplus_{i \in O} V(t+i) \;\oplus \bigoplus_{i:\, g_i \in \{2,3\}} U(t+i) \;\oplus\; \sigma_2\bigl(U(t+i) : i \in O\bigr).
\]
The first register is a standalone linear feedback shift register; the second has nonlinear feedback coupled to the first, and the code is read from $V$.
\fi

\section{Derivation of the \IZtwo\ Family}\label{app:iz2}\label{app:bg}

The algebraic construction of the \IZtwo\ sequence family is presented here, along with the family's balance, correlation properties, and implementation details. We make use of the background on Galois rings provided in Appendix~\ref{app:gr}. The correlation analysis follows that in \textcite{KumarMishraDharmappaArXiv}.  The Family~$\calD$ considered there however, corresponds to a different choice of $f(x)$ and $\theta$. Throughout, $m = 2k = 10$ and $n = 2^m - 1 = 1023$.

\subsection{The Quaternary Family \texorpdfstring{$\calD$}{D}}\label{app:iz2-gen}

Let $\alpha$ be a root of the primitive polynomial $f(x) = x^{10}+x^8+x^7+x^5+1$, and let $\xi \in \GR(4,10)$ be the Teichm\"uller lift of $\alpha$. The minimal polynomial of $\xi$ can be computed as the Graeffe lift~\eqref{eq:graeffe} of $f$, which gives us $m_\xi(x) = x^{10}+2x^9+x^8+3x^7+2x^6+x^5+2x^4+1$. We will identify a field element $y = \sum_{i=0}^{9} b_i \alpha^i$ with its 10-bit coefficient vector $(b_0,\dots,b_9)$.  Also, we will use $\hat y$ to denote the Teichm\"uller lift of an element $y$ in the finite field. Let
\[
\theta = \alpha^3+\alpha^5+\alpha^8, \quad \text{it can be verified that} \qquad \tr(\theta) = 1, \quad \text{and} \quad T(\hat\theta) = 1.
\]
We set $\beta = \xi(1 + 2\theta)$ and set $H = \{y : b_3 = 0\}$. It follows that $H$ is a hyperplane of $\F_{2^{10}}$ such that $1 \in H$, but $\theta \notin H$.  Thus $H$ contains exactly one of $y$ and $y + \theta$ for every $y \in \F_{2^m}$.  The quaternary Family~$\calD$ of \textcite{TangUdaya2007} having length 2046 can be described as the collection of quaternary sequences
\begin{equation}\label{eq:famD}
Q_{x,y}(t) = x\,3^t + T\bigl((1+2y)\beta^t\bigr) \in \Z_4, \qquad t = 0, 1, \dots, 2045,
\end{equation}
with $x \in \{0,1\}$ and $y \in H$. This family is of size $2 \times 512 = 1024$ and length 2046. Other choices of $f(x)$ and $\theta$ are possible and yield the same balance and even-correlation properties.  The present choice was arrived at as a result of numeric optimization for desirable properties such as odd correlation.

The binary Family \IZtwo\ was derived from the parent family \PIZtwo\ of the 1024 sequences $v_{x,y}(t) = \MSB\, Q_{x,y}(t)$, $t = 0, 1, \dots, 2045$, $Q_{x,y} \in$ Family~$\calD$.

\ifextended
\paragraph{Two Properties of Family~$\calD$.} Since $(1+2\theta)^2 = 1$ and $n$ is odd, $\beta$ has order $2n = 2046$, with
\begin{equation}\label{eq:betat}
\beta^t = \xi^t \quad (t \text{ even}), \qquad \beta^t = \xi^t(1 + 2\theta) \quad (t \text{ odd}).
\end{equation}
\begin{lemma}\label{lem:half}
$Q_{x,y}(t+n) = Q_{x,\,y+\theta}(t) + 2x$, hence $v_{x,y}(t+n) = v_{x,\,y+\theta}(t) \oplus x$.
\end{lemma}
\begin{proof}
Since $n$ is odd, $3^{t+n} = 3 \cdot 3^t$, and by~\eqref{eq:betat} $\beta^n = 1+2\theta$. So $Q_{x,y}(t+n) = 3x\,3^t + T\bigl((1+2y)(1+2\theta)\beta^t\bigr)$, with $(1+2y)(1+2\theta) = 1+2(y+\theta)$ and $3x\,3^t = x\,3^t + 2x$ in $\Z_4$.
\end{proof}
A shift by half a period therefore maps the label $y$ to $y + \theta$, complemented when $x = 1$. This is why $y$ is taken from a hyperplane $H$ that contains exactly one of $y$ and $y + \theta$ for every $y$.
\fi

\subsection{Balance}\label{app:iz2-qbal}\label{app:iz2-bal}

\paragraph{Quaternary Balance.} Let $\sigma_{x,y} = \sum_{t=0}^{2045} \imath^{Q_{x,y}(t)}$ denote the quaternary balance of $Q_{x,y}(t)$. Splitting this sum into even and odd values of $t$ gives
\[
\sigma_{x,y} = \imath^{x}\bigl(\Gamma(1+2\hat y) - 1\bigr) + \imath^{3x}\bigl(\Gamma(1+2\widehat{y+\theta}) - 1\bigr),
\]
\ifextended
since, by~\eqref{eq:betat}, for even $t$, $3^t = 1$ and $\beta^t = \xi^t$, while for odd $t$, $3^t = 3$ and $(1+2y)\beta^t = \bigl(1 + 2(y+\theta)\bigr)\xi^t$; and as $t$ runs over the even, or over the odd, residues modulo 2046, $\xi^t$ runs over $\mathcal{T} \setminus \{0\}$, since $n$ is odd;
\fi
and, using Theorem~\ref{thm:gamma}, \eqref{eq:teichadd} and~\eqref{eq:T2y}, this reduces to
\begin{equation}\label{eq:qbal}
\sigma_{x,y} = \epsilon_x - 32\,\imath^{\,x+1-T(\hat y)}\Bigl[\,1 + \imath^{\,2x - T(\hat\theta)}\,(-1)^{\tr(y\theta)}\Bigr],
\qquad \epsilon_x = -(\imath^x + \imath^{3x}) = \begin{cases} -2, & x = 0,\\ 0, & x = 1. \end{cases}
\end{equation}

\ifextended
Indeed, by Theorem~\ref{thm:gamma} with $k = 5$, $\Gamma(1+2\hat\gamma) = -32\,\imath^{1-T(\hat\gamma)}$, and by~\eqref{eq:teichadd} and~\eqref{eq:T2y}, $T(\widehat{y+\theta}) = T(\hat y) + T(\hat\theta) + 2\tr(y\theta)$. With $T(\hat\theta) = 1$, the bracket in~\eqref{eq:qbal} is $1 - \imath\,(-1)^{x + \tr(y\theta)}$, that is, $1 - \imath$ when $\tr(y\theta) = x$ and $1 + \imath$ otherwise.

\fi
\paragraph{Binary Balance.} By~\eqref{eq:q2b-bal}, the balance of $v_{x,y}$ equals $\Re\bigl((1-\imath)\,\sigma_{x,y}\bigr)$.  Setting $a = \imath^{\,x+1-T(\hat y)}$, \ifextended\else it can be shown that \fi the binary balance is given by
\[
\sum_t (-1)^{v_{x,y}(t)} = \epsilon_x + \begin{cases} -64\,\Im (a), & \tr(y\theta) = x,\\ -64\,\Re (a), & \tr(y\theta) \neq x. \end{cases}
\]
\ifextended
Indeed, $\Re\bigl((1-\imath)\,\epsilon_x\bigr) = \epsilon_x$, and in~\eqref{eq:qbal} $(1-\imath)(1-\imath) = -2\imath$ and $(1-\imath)(1+\imath) = 2$.
\fi
Thus the binary balance depends upon the values of $x$, $T(\hat y)$ and $\tr(y\theta)$. Since $\tr(y) = \overline{T(\hat y)}$, it turns out that it is more convenient and more compact to express the balance as a function of $x$, $T(\hat y)$ and $\tr((1+\theta)y) = \tr(y) + \tr(y\theta)$.  This is carried out below and as can be seen, the table shows the balance to be six-valued:
\begin{center}
\begin{tabular}{cccr}
\hline
$x$ & $\tr\bigl((1+\theta)y\bigr)$ & $T(\hat y)$ & balance \\
\hline
0 & 1 & any & $-2$ \\
0 & 0 & 0, 1 & $-66$ \\
0 & 0 & 2, 3 & $62$ \\
\hline
\end{tabular}
\qquad\qquad
\begin{tabular}{cccr}
\hline
$x$ & $\tr\bigl((1+\theta)y\bigr)$ & $T(\hat y)$ & balance \\
\hline
1 & 1 & any & $0$ \\
 1 & 0 & 1, 2 & $-64$ \\
 1 & 0 & 3, 0 & $64$ \\
\hline
\end{tabular}
\end{center}
\ifextended
Indeed, since $\tr(y) = \overline{T(\hat y)}$, the value $a = \imath^{\,x+1-T(\hat y)}$ is real when $\tr(y) \neq x$ and imaginary when $\tr(y) = x$. The term $\pm 64$ therefore vanishes exactly when $\tr(y\theta) = x$ and $\tr(y) \neq x$, or $\tr(y\theta) \neq x$ and $\tr(y) = x$, that is, when $\tr\bigl((1+\theta)y\bigr) = 1$, whatever $x$; otherwise its sign is determined by $T(\hat y)$, as in the table.
\fi
Thus $v_{x,y}$ is balanced, with balance $2$ for $x = 0$ and $0$ for $x = 1$, if and only if
\begin{equation}\label{eq:balcond}
\tr\bigl((1+\theta)\,y\bigr) = 1 .
\end{equation}
This is a linear condition on $y$ that holds for exactly half of the 1024 sequences.  It is equivalent to
\[
b_0 \oplus b_5 \oplus b_7 \oplus b_8 \oplus b_9 = 1,
\]
appearing in \eqref{eq:balance}. \ifextended Indeed, $\tr\bigl((1+\theta)y\bigr) = \sum_i b_i\,\tr\bigl((1+\theta)\alpha^i\bigr)$, and $\tr\bigl((1+\theta)\alpha^i\bigr) = 1$ exactly for $i \in \{0, 5, 7, 8, 9\}$. \fi Symbol balance thus reduces the available family size from 1024 to 512.

\subsection{Correlation}\label{app:iz2-quat}\label{app:iz2-bin}\label{app:iz2-size}

\paragraph{Quaternary Correlation.}For simplicity, let us write $Q_1$ and $Q_2$ in place of $Q_{x_1,y_1}$ and $Q_{x_2,y_2}$ respectively. Let
\begin{equation}
\phi_{12}(\tau) = \sum_{t=0}^{2045} \imath^{Q_1(t+\tau)-Q_2(t)},
\end{equation}
denote their quaternary correlation over one period. Splitting the sum into even and odd values of $t$ allows us to express this correlation in terms of correlations of sequences of the quaternary Family~$\calA$ \parencite{Sole1989,BoztasHammonsKumar1992},
\begin{equation}\label{eq:phi-split}
\phi_{12}(\tau) = \begin{cases}
\imath^{\,x_1 - x_2}\bigl[\psi(y_1, y_2, \tau) + (-1)^{x_1 - x_2}\,\psi(y_1+\theta, y_2+\theta, \tau)\bigr], & \tau \text{ even},\\[2pt]
\imath^{\,3x_1 - x_2}\bigl[\psi(y_1+\theta, y_2, \tau) + (-1)^{x_1 - x_2}\,\psi(y_1, y_2+\theta, \tau)\bigr], & \tau \text{ odd},
\end{cases}
\end{equation}
where
\begin{equation}
    \psi(z_1, z_2, \tau) = \sum_{t=0}^{n-1} \imath^{\,T((1+2z_1)\xi^{t+\tau}) - T((1+2z_2)\xi^{t})},
\end{equation} is the quaternary correlation of a pair of sequences belonging to quaternary Family~$\calA$. Each $\psi$ is an exponential sum of the form $\Gamma(z) - 1$. By making use of \eqref{eq:teichadd}, Theorem~\ref{thm:gamma} \parencite[Sec.~IV]{KumarDharmappaMishra2024}, and the fact that $\theta \notin H$ for the shift $\tau = n$, one can show\ifextended, as in \parencite[Thm.~3.1]{KumarMishraDharmappaArXiv} and as proved below,\else{} using \parencite[Thm.~3.1]{KumarMishraDharmappaArXiv},\fi{} that apart from the peak $2046$ at $\tau = 0$ and  $(x_1,y_1) = (x_2,y_2)$, we have
\begin{equation}\label{eq:thmquat}
\phi_{12}(\tau) \in \{0, \pm 2\} \cup \bigl\{\, \epsilon + 32(\pm 1 \pm \imath) : \epsilon \in \{0, \pm 2\} \,\bigr\}.
\end{equation}

\ifextended
\paragraph{Proof of~\eqref{eq:thmquat}.} The sum $\psi(z_1,z_2,\tau)$ is $\Gamma(z) - 1$ with $z = \xi^{\tau}(1+2z_1) - (1+2z_2)$. If $\xi^\tau = 1$, then $z = 2(z_1 + z_2)$, and $\psi = n$ when $z_1 = z_2$ and $\psi = -1$ otherwise. If $\xi^\tau \neq 1$, write $\xi^\tau - 1$ in two-digit form with~\eqref{eq:teichadd}; this brings $z$ to the form $\omega_1 + 2\omega_2$ with $\bar\omega_1 = 1 + \alpha^\tau \neq 0$, and Theorem~\ref{thm:gamma} gives
\begin{equation}\label{eq:psi}
\psi(z_1, z_2, \tau) = -1 - 32\,\imath^{\,1 - T(\hat e)}, \qquad
e = \mu + z_1 + (z_1 + z_2)\,\mu^2, \qquad \mu = (1 + \alpha^\tau)^{-1/2},
\end{equation}
where $e = \bar\omega_2/\bar\omega_1$ \parencite[Sec.~IV]{KumarDharmappaMishra2024}.

Within each line of~\eqref{eq:phi-split}, the two values of $e$ differ by $\theta$, so that their traces differ by $T(\hat\theta) + 2\tr(e\theta)$, as in Appendix~\ref{app:iz2-qbal}. For even $\tau \neq 0$, with $e = e(y_1, y_2, \tau)$,
\begin{equation}\label{eq:phiclosed}
\imath^{\,x_2 - x_1}\phi_{12}(\tau) = -\bigl[1 + (-1)^{x_1 - x_2}\bigr] - 32\,\imath^{\,1 - T(\hat e)}\Bigl[\,1 + (-1)^{x_1 - x_2}\,\imath^{-T(\hat\theta)}\,(-1)^{\tr(e\theta)}\Bigr];
\end{equation}
for odd $\tau \neq n$ the same holds with $\imath^{\,x_2 - 3x_1}$ on the left and $e = e(y_1 + \theta, y_2, \tau)$. This is the closed form of \textcite[Thm.~3.1]{KumarMishraDharmappaArXiv}. Since $T(\hat\theta)$ is odd, $\imath^{-T(\hat\theta)} = \pm\imath$, and the second bracket is $1 \pm \imath$; it never vanishes. Hence, for $\tau \notin \{0, n\}$,
\begin{equation}\label{eq:philarge}
\phi_{12}(\tau) = \epsilon + 32(\pm 1 \pm \imath), \qquad \epsilon = -\imath^{\,c}\bigl[1 + (-1)^{x_1 - x_2}\bigr] \in \{0, \pm 2\},
\end{equation}
with $c = x_1 - x_2$ for even $\tau$ and $c = 3x_1 - x_2$ for odd $\tau$; $\epsilon$ is real, since it vanishes unless $x_1 = x_2$.

\paragraph{The trivial shifts.} The only shifts with $\xi^\tau = 1$ are $\tau = 0$ and $\tau = n$. At $\tau = 0$, both halves of~\eqref{eq:phi-split} equal $n$ when $y_1 = y_2$, giving the peak $2046$ when also $x_1 = x_2$, and $0$ otherwise; when $y_1 \neq y_2$, both halves equal $-1$ and $\phi_{12}(0) \in \{0, -2\}$. At $\tau = n$, a half equals $n$ only if $y_2 = y_1 + \theta$, which $H$ excludes; both halves then equal $-1$ and $\phi_{12}(n) \in \{0, \pm 2\}$. Together with~\eqref{eq:philarge}, this proves~\eqref{eq:thmquat}.

\fi
\paragraph{Binary Correlation.} By Lemma~\ref{lem:q2b}, the correlation of $v_{x_1,y_1}$ and $v_{x_2,y_2}$ is given in terms of quaternary correlation by $\rho_{12}(\tau) = \Re\,(\phi_{12}(\tau)) + \Im\,(\Delta_{12}(\tau))$. Since $-Q_2(t) = 3x_2\,3^t + T\bigl((1 + 2(y_2+1))\beta^t\bigr)$, the anti-correlation $\Delta_{12}$ is a correlation of the same form as $\phi_{12}$, with $x_2$ replaced by $3x_2$ and $y_2$ by $y_2 + 1$.
For $\tau \neq 0$, it also takes the values listed in \eqref{eq:thmquat}. At $\tau = 0$, we have $\Delta_{12}(0) = \sum_t \imath^{\,Q_1(t)+Q_2(t)}$, and since $(1+2y_1)+(1+2y_2) = 2(1+y_1+y_2)$, \eqref{eq:T2y} gives $Q_1(t)+Q_2(t) = (x_1+x_2)\,3^t + 2\tr\bigl((1+y_1+y_2)\alpha^t\bigr)$. As $t$ runs over the even, respectively odd, values in $[0,2n)$, $3^t = 1$, respectively $3$, while $\alpha^t$ runs once through the nonzero elements of $\F_{2^m}$. It follows that
\[
\Delta_{12}(0) = \begin{cases} -2\,\Re\bigl(\imath^{\,x_1+x_2}\bigr), & y_2 \neq y_1 + 1,\\ \phantom{-}2n\,\Re\bigl(\imath^{\,x_1+x_2}\bigr), & y_2 = y_1 + 1. \end{cases}
\]
In either case $\Delta_{12}(0)$ is real and does not contribute to $\Im\,(\Delta_{12})$. It follows that, apart from the peak at $\tau = 0$ for $(x_1,y_1) = (x_2,y_2)$, $|\Re\,(\phi_{12}(\tau))| \le 34$ and $|\Im\,(\Delta_{12}(\tau))| \le 32$, so that $|\rho_{12}(\tau)| \le 66$, and furthermore\ifextended, as shown below,\else{} it can be verified that\fi
\[
\rho_{12}(\tau) \in \{0, \pm 2, \pm 62, \pm 64, \pm 66\},
\]
and this is as listed previously in the paper in \eqref{eq:spectrum}. Thus, the maximum magnitude is $66$ .

\ifextended
\paragraph{The nine values.} For $\tau \notin \{0, n\}$, \eqref{eq:philarge} gives $\Re\,\phi_{12}(\tau) = \epsilon \pm 32$ with $\epsilon \in \{0, \pm 2\}$. The anti-correlation $\Delta_{12}$ is a correlation of the same form, with $(x_2, y_2)$ replaced by $(3x_2, y_2 + 1)$, so that~\eqref{eq:philarge} also applies to it, with a real $\epsilon'$ in place of $\epsilon$, and $\Im\,\Delta_{12}(\tau) = \pm 32$. Therefore
\[
\rho_{12}(\tau) = \epsilon \pm 32 \pm 32 \in \{\epsilon,\ \epsilon \pm 64\} \subseteq \{0, \pm 2, \pm 62, \pm 64, \pm 66\}.
\]
At $\tau = 0$, $\Delta_{12}(0)$ is real, as shown above, and $\phi_{12}(0) \in \{0, -2\}$ apart from the peak. At $\tau = n$, $\phi_{12}(n) \in \{0, \pm 2\}$, and $\Delta_{12}(n)$ is real, since a half of it equals $n$ only if $y_1 + \theta = y_2 + 1$, which is impossible because $1 \in H$ and $\theta \notin H$ imply $\theta + 1 \notin H$. Hence $\rho_{12}(0), \rho_{12}(n) \in \{0, \pm 2\}$ apart from the peak. This proves~\eqref{eq:spectrum}. We also confirmed numerically, over all pairs of the 1024 sequences and all shifts, that exactly these nine values occur.
\fi

\subsection{The Linear Recursion}\label{app:iz2-impl}

By Appendix~\ref{app:gr-seq}, $T((1+2y)\beta^t)$ satisfies the linear recursion whose characteristic polynomial is the minimal polynomial $m_\beta(x)$ of $\beta$, and $x\,3^t$ that with characteristic polynomial $x + 1$. To determine the minimal polynomial $m_{\beta}(x)$ of $\beta$, we proceed as follows.  We write $m_\xi(x) = f(x) + 2h(x)$ and since $(1+2\theta)^i = 1 + 2i\theta$, one can express $m_{\beta}(x)$ in the form $m_\beta(x) = f(x) + 2r(x)$.  \ifextended Then\else One can then show that\fi{} $r(x)$ is the unique binary polynomial of degree less than 10 satisfying $r(\alpha) = h(\alpha) + \theta\,\alpha f'(\alpha)$.  This gives
\[
m_\beta(x) = x^{10} + 2x^9 + x^8 + x^7 + 2x^6 + x^5 + 2x^4 + 3 .
\]
\ifextended
Indeed, here $h(x) = x^9 + x^7 + x^6 + x^4$, so that $f(\xi) = 2h(\xi)$, and
\[
f(\beta) = \sum_i f_i\, \xi^i (1 + 2i\theta) = f(\xi) + 2\theta\,\xi f'(\xi) = 2\bigl(h(\xi) + \theta\,\xi f'(\xi)\bigr).
\]
Since $2r(\beta) = 2r(\xi)$, the polynomial $f(x) + 2r(x)$ vanishes at $\beta$ exactly when $r(\alpha) = h(\alpha) + \theta\,\alpha f'(\alpha)$ in $\F_{2^{10}}$; it is then the minimal polynomial of $\beta$, since its reduction $f$ is irreducible. With $f'(x) \equiv x^6 + x^4$ and $\theta = \alpha^3 + \alpha^5 + \alpha^8$, this gives $r(x) = x^9 + x^6 + x^4 + 1$, and hence the polynomial $m_\beta(x)$ above.
\fi
Every sequence of Family~$\calD$ therefore satisfies the linear recursion with characteristic polynomial
\[
(x+1)\,m_\beta(x) = x^{11} + 3x^{10} + 3x^9 + 2x^8 + 3x^7 + 3x^6 + 3x^5 + 2x^4 + 3x + 3,
\]
and this is as stated in \eqref{eq:Q11}.
\ifextended
Complementing a sequence adds the constant 2, which also satisfies~\eqref{eq:Q11} because $(x+1)\,m_\beta(x)$ has even coefficient sum; cyclic shifts change only the initial state. In~\eqref{eq:Q11}, the coefficients are odd, and equal to 1, at the taps $O = \{0, 1, 5, 6, 7, 9, 10\}$, and equal to 2 at the taps $\{4, 8\}$; the rule of Appendix~\ref{app:gr-bin} then gives the binary recursions~\eqref{eq:U11} and~\eqref{eq:V11}.
\fi

\section{Derivation of the \IZten\ Family}\label{app:iz10}

We follow the approach adopted in the IEEE Transactions paper of \textcite{KumarDharmappaMishra2024}.  While the constituent sequence family and the method of interleaving stay the same, the selection of sequences is quite different.  In particular, two of the constituent sequences are each selected twice in the present construction and this permits a larger family of interleaved sequences to be constructed. We use \CIZten\ to denote the constituent family from which the interleaved sequences are drawn.

\subsection{The Constituent Family \CIZten}\label{app:iz10-cons}

\paragraph{Definition.} Let $\alpha$ be a root of the primitive polynomial $f(x) = x^{10}+x^9+x^5+x^2+1$ and $\xi \in \GR(4,10)$ its Teichm\"uller lift, having minimal polynomial $m_\xi(x) = x^{10}+3x^9+2x^7+2x^6+x^5+x^2+2x+1$. The specific choice of $f(x)$ was arrived at via numerical optimization to achieve lowered odd correlation values. Let $\beta = 3\xi$.  Set
\[
H = \{\, y : \tr(\eta\, y) = 0 \,\}, \ \ \text{ with } \ \ \eta = 1+\alpha^2+\alpha^3+\alpha^4+\alpha^7+\alpha^8+\alpha^9.
\]
It can be verified that $H$ consists of the elements $y=\sum_{i=0}^9 b_i \alpha^i$ with $b_0 \oplus b_1 \oplus b_2 \oplus b_7 \oplus b_8 \oplus b_9 = 0$.  It follows that $H$ contains exactly one of $y$ and $y + 1$ for every $y$. We set $\delta = \eta + 1 = \alpha^2+\alpha^3+\alpha^4+\alpha^7+\alpha^8+\alpha^9$. It can be verified that $\delta \in H$ and $\tr(\delta) = 1$. The constituent family \CIZten\ consists of the $2 \times 512 = 1024$ sequences
\begin{equation}\label{eq:Kdef}
K_{x,y}(\ell) = \MSB\Bigl\{ x\,3^{\ell} + T\bigl((1+2y)\beta^{\ell}\bigr) \Bigr\}, \qquad x \in \{0,1\},\ y \in H,\ \ell = 0, 1, \dots, 2045,
\end{equation}
i.e., the sequences resulting from applying the MSB map to the sequences in quaternary Family~$\mathcal{K}$ of Section~\ref{sec:iz10-cons}.

\paragraph{Symbol Balance.} From Theorem~\ref{thm:gamma}, the balance of $K_{x,y}$ is given by \parencite[eqs.~(28), (36)--(41)]{KumarDharmappaMishra2024}
\[
\sum_{\ell} (-1)^{K_{x,y}(\ell)} = -2\,\Re\,\imath^{x} - 64\,\Re\,\imath^{\,x + 1 - T(\hat y)} \ifextended .\else ,\fi
\]
\ifextended
This may be seen as follows. Since $\beta^\ell = 3^\ell \xi^\ell$, we have $K_{x,y}(\ell) = \MSB\bigl\{3^{\ell}\,Q'_{x,y}(\ell)\bigr\}$ with $Q'_{x,y}(\ell) = x + T\bigl((1+2y)\xi^{\ell}\bigr)$, a sequence of period $n$. Because of the factor $3^\ell$ and since $n$ is odd, the chips $K(\ell)$ and $K(\ell+n)$ are $\MSB(Q)$ and $\MSB(3Q)$ of the same symbol $Q = Q'_{x,y}(\ell)$, in some order. Checking the 16 cases shows that, for $a, b \in \Z_4$,
\begin{equation}\label{eq:gray}
(-1)^{\MSB a + \MSB b} + (-1)^{\MSB(3a) + \MSB(3b)} = 2\,\Re\,\imath^{\,a - b} .
\end{equation}
With $b = 0$, pairing the chips $\ell$ and $\ell + n$ gives $\sum_{\ell} (-1)^{K_{x,y}(\ell)} = 2\,\Re \sum_{\ell \in \Z_n} \imath^{\,Q'_{x,y}(\ell)} = 2\,\Re\bigl(\imath^{x}(\Gamma(1+2\hat y) - 1)\bigr)$, and Theorem~\ref{thm:gamma} gives the expression above. Its second term vanishes exactly when $x + 1 - T(\hat y)$ is odd, that is, when $\tr(y) = x$.
\fi
\ifextended The balance thus takes\else which takes\fi{} one of six values, determined by $x$, $\tr(y)$ and $T(\hat y)$ as tabulated below:
\begin{center}
\begin{tabular}{cccr}
\hline
$x$ & $\tr(y)$ & $T(\hat y)$ & balance \\
\hline
0 & 0 & 0, 2 & $-2$ \\
0 & 1 & 1 & $-66$ \\
0 & 1 & 3 & $62$ \\
\hline
\end{tabular}
\qquad\qquad
\begin{tabular}{cccr}
\hline
$x$ & $\tr(y)$ & $T(\hat y)$ & balance \\
\hline
1 & 1 & 1, 3 & $0$ \\
1 & 0 & 0 & $64$ \\
1 & 0 & 2 & $-64$ \\
\hline
\end{tabular}
\end{center}
Thus, the constituent sequence $K_{x,y}$ is balanced if and only if $\tr(y) = x$, else, $K_{x,y}$ is unbalanced. The balance of an interleaved code is the sum of the balances of its five constituent sequences, each with a minus sign if its column is flipped.

\paragraph{Correlation.} For constituent sequences associated to parameters $c = (x_i, y_i)$ and $c' = (x_j, y_j)$ in \CIZten, Lemma~\ref{lem:q2b} and Theorem~\ref{thm:gamma} give us that the correlation at even shifts $\lambda \neq 0$ \parencite[Sec.~IV]{KumarDharmappaMishra2024} is given by,
\begin{equation}\label{eq:Kcorr}
\phi(c, c', \lambda) = -2\,\Re\,\imath^{\,x_i - x_j} - 64\,\Re\,\imath^{\,x_i - x_j + 1 - T(\hat e)}, \qquad e = \mu + y_i + (y_i + y_j)\mu^2, \quad \mu = (1 + \alpha^\lambda)^{-1/2}.
\end{equation}
The same expression holds for odd values of the shift parameter $\lambda \neq n$.  The only changes are that we have $3x_i$ in place of $x_i$ and $e' = 1 + \mu + \mu^2 + y_i + (y_i + y_j)\mu^2$ in place of $e$.  It follows that in either case, $\phi(c, c', \lambda) \in \{0, \pm 2, \pm 62, \pm 64, \pm 66\}$.
\ifextended
Indeed, by~\eqref{eq:gray}, with $a = Q'_i(\ell + \lambda)$ or $3Q'_i(\ell + \lambda)$ according as $\lambda$ is even or odd, $\phi(c, c', \lambda)$ is $2\,\Re$ of a correlation, over one period $n$, of two sequences of Family~$\calA$, which~\eqref{eq:psi} evaluates. At $\lambda = 0$, $\phi = 2046$ for $c = c'$, and otherwise $\phi = 0$ if $x_i \neq x_j$ and $-2$ if $x_i = x_j$; at $\lambda = n$, $\phi \in \{0, \pm 2\}$, because $y_i + y_j \neq 1$ for $y_i, y_j \in H$. Each nontrivial value is a small part, $0$ or $\pm 2$, plus a large part, $0$ or $\pm 64$.
\fi

\subsection{The Linear Recursion}\label{app:iz10-impl}

By Appendix~\ref{app:gr-seq}, $T((1+2y)\beta^{\ell})$ satisfies the linear recursion whose characteristic polynomial is the minimal polynomial $m_\beta(x)$ of $\beta$. Since $\beta = 3\xi = -\xi$ and $m = 10$ is even, $m_\beta(x) = m_\xi(-x)$, which gives
\[
m_\beta(x) = x^{10}+x^9+2x^7+2x^6+3x^5+x^2+2x+1 .
\]
Every sequence of Family~$\mathcal{K}$ therefore satisfies the linear recursion with characteristic polynomial $(x+1)\,m_\beta(x)$, given in \eqref{eq:Q11K}. %
\ifextended
As in Appendix~\ref{app:iz2-impl}, complementing adds the constant 2, which also satisfies~\eqref{eq:Q11K}. In~\eqref{eq:Q11K}, the odd coefficients are at $O = \{0, 1, 2, 3, 5, 6, 9\}$, those equal to 3 at $\{0, 3, 6, 9\}$, and those equal to 2 at $\{8, 10\}$; the rule of Appendix~\ref{app:gr-bin} gives~\eqref{eq:U11K} and~\eqref{eq:V11K}.

\paragraph{The 55-Stage Recursion.} Let $W(t) = Q^{(j)}(\ell) + 2\epsilon_j$, $j = t \bmod 5$, $\ell = t \bmod 2046$, be the interleaved quaternary sequence. For fixed $j$, the subsequence $W(5u + j)$ equals $x\,3^{5u+j} + T\bigl((1+2y_j)\beta^{j}(\beta^5)^{u}\bigr) + 2\epsilon_j$. Since $3^5 = 3$ and $2 = 2 \cdot 3^u$, it is a combination of $3^u$ and of a trace sequence in the powers of $\beta^5$. It therefore satisfies the recursion with characteristic polynomial $(x+1)\,m_{\beta^5}(x)$, where
\[
m_{\beta^5}(x) = x^{10} + 2x^7 + 2x^5 + x^4 + x^3 + x + 1
\]
is the minimal polynomial of $\beta^5 = -\xi^5$. Since the same recursion holds in every residue class modulo~5, $W$ satisfies it with every tap spread out by a factor of 5, which is~\eqref{eq:W55}.
\fi

\subsection{Correlation of Interleaved Codes}\label{app:iz10-crt}\label{app:iz10-closed}

As per CRT-based interleaving, a shift by $\tau$ corresponds to (i) a row shift by $\lambda = \tau \bmod 2046$ and (ii) a column shift by $\nu=\tau \bmod 5$, of the $(2n \times 5)$ array associated to an interleaved sequence of length $10n$. The construction employs column flips, in which carefully selected columns are complemented (each and every symbol $s$ in the column is replaced by $1 \oplus s$), to ensure balance and/or lower correlation values. In the presence of these flipping factors, the correlation of codes $a$ and $b$ with constituents $c^{(a)}_j$, $c^{(b)}_j$ and columnar flips $\epsilon^{(a)}_j$, $\epsilon^{(b)}_j$ is given by
\begin{equation}\label{eq:crtsum}
\Omega_{ab}(\tau) = \sum_{j \in \Z_5} (-1)^{\epsilon^{(a)}_{j \oplus \nu} + \epsilon^{(b)}_{j}}\, \phi\bigl(c^{(a)}_{j \oplus \nu},\, c^{(b)}_{j},\, \lambda\bigr),
\end{equation}
with $\oplus$ addition modulo 5. Each term of~\eqref{eq:crtsum} is at most 66, apart from the value of 2046 when $\lambda = 0$.  However, when $ \lambda=0$, appropriate column flips ensure that any correlation value of $\pm 2046$ is cancelled by a value of opposite sign (Section~\ref{sec:iz10-build}).

\subsection{The Sum-Constant, Trace-Different Property}\label{app:iz10-bound}

This property holds the key to reducing the maximum even-correlation value from $330$ to $266$. By \textcite[Property~1 and Theorem~1]{KumarDharmappaMishra2024}, if for every pair of codes and every $\nu$ two terms of~\eqref{eq:crtsum}, say $j = j_1$ and $j = j_2$, have equal parameter sums $y^{(a)}_{j\oplus\nu} + y^{(b)}_j$ (\emph{sum constant}) but $\tr\bigl(y^{(a)}_{j_1\oplus\nu}\bigr) \neq \tr\bigl(y^{(a)}_{j_2\oplus\nu}\bigr)$ (\emph{trace different}), then one of the five terms is at most 2.
This results in the desired reduction in maximum correlation magnitude: $|\Omega_{ab}| \le 4\,(2^{k+1} + 2) + 2 = 266$. For codes with constituent sequence parameters $(p, p, p+\delta, p+\delta, r)$ and $(q, q, q+\delta, q+\delta, s)$, the parameter sums can be arranged in the form of the matrix appearing in Table~\ref{tab:summatrix}, with $\Sigma = p + q$. The terms of~\eqref{eq:crtsum} for a given $\nu$ lie on one of its wrapped diagonals. Every wrapped diagonal contains two equal sums, $\Sigma$ or $\Sigma + \delta$ (sum constant), in rows with parameters $p$ and $p+\delta$, whose traces differ since $\tr(\delta) = 1$ (trace different). For example, for $\nu = 1$, rows~1 and~3 both give $\Sigma$. This leads to the bound in Theorem~\ref{thm:iz10}.

\ifextended
\paragraph{When a term is small.} By~\eqref{eq:Kcorr}, the large part of the term of~\eqref{eq:crtsum} for column $j$ vanishes exactly when $x_a - x_b + 1 - T(\hat e_j)$ is odd, with $e_j = e\bigl(y^{(a)}_{j\oplus\nu}, y^{(b)}_j, \lambda\bigr)$, that is, when $\tr(e_j)$ has a prescribed parity. Since
\[
\tr(e_j) = \tr(\mu) + \tr\bigl(y^{(a)}_{j\oplus\nu}\bigr) + \tr\bigl(\mu^2\,(y^{(a)}_{j\oplus\nu} + y^{(b)}_j)\bigr),
\]
two columns $j_1$, $j_2$ whose parameter sums are equal (sum constant), but whose row parameters $y^{(a)}_{j\oplus\nu}$ have different traces (trace different), have values of $\tr(e_j)$ of opposite parity. Exactly one of the two terms then has no large part, and is at most 2 in magnitude. The same holds for odd $\lambda$, with $3x_a$ in place of $x_a$ and $e'$ in place of $e$.
\fi

\begin{table}[!ht]
\caption{Sum Matrix of Two \IZten\ Codes.  The $(i,j)$th entry is $y^{(a)}_i + y^{(b)}_j$, with $\Sigma = p + q$. Entries involving the parameter of the fifth constituent sequence are not relevant here and these are indicated by an $\times$.}
\label{tab:summatrix}
\centering
\begin{tblr}{colspec={Q[l]||Q[c]Q[c]Q[c]Q[c]Q[c]},
row{even}={white,font=\small},row{odd}={bg=black!10,font=\small},
row{1}={bg=black!20,font=\bfseries\small},hline{Z}={1pt,solid,black!60},rowsep=1pt,colsep=10pt}
 & $q$ & $q$ & $q+\delta$ & $q+\delta$ & $s$ \\ \hline \hline
$p$ & $\Sigma$ & $\Sigma$ & $\Sigma+\delta$ & $\Sigma+\delta$ & $\times$ \\
$p$ & $\Sigma$ & $\Sigma$ & $\Sigma+\delta$ & $\Sigma+\delta$ & $\times$ \\
$p+\delta$ & $\Sigma+\delta$ & $\Sigma+\delta$ & $\Sigma$ & $\Sigma$ & $\times$ \\
$p+\delta$ & $\Sigma+\delta$ & $\Sigma+\delta$ & $\Sigma$ & $\Sigma$ & $\times$ \\
$r$ & $\times$ & $\times$ & $\times$ & $\times$ & $\times$ \\
\end{tblr}
\end{table}

\begin{theorem}\label{thm:iz10}
Let every interleaved spreading code have constituent sequences with parameters $(A,A,B,B,C)$ with $A = (x,p)$, $B = (x,p+\delta)$ and any $C$, with all parameters lying in the hyperplane $H$, and the same term $\delta \in H$ with $\tr(\delta) = 1$ employed in every code.  Also no constituent sequence is shared across codes.

The columnar flipping factors $\epsilon_j$ are chosen such that $\epsilon_0 + \epsilon_1 + \epsilon_2 + \epsilon_3 =  1 \pmod{2}$. Then every nontrivial even correlation has magnitude at most $4\,(2^{k+1} + 2) + 2 = 266$.
\end{theorem}
\ifextended
\begin{proof}
Let $\lambda = \tau \bmod 2046$ and $\nu = \tau \bmod 5$. A flip changes the sign of the terms of its column in~\eqref{eq:crtsum} and nothing else, so it does not affect the magnitude of any term.

If $\lambda \notin \{0, n\}$, every term of~\eqref{eq:crtsum} is at most $66 = 2^{k+1} + 2$ in magnitude. Every wrapped diagonal of Table~\ref{tab:summatrix} contains two entries with the same sum, $\Sigma$ or $\Sigma + \delta$, in rows with parameters $p$ and $p+\delta$, whose traces differ: for $\nu = 0, 1, 2, 3, 4$, these are rows $\{1, 3\}$, $\{2, 4\}$, $\{1, 3\}$, $\{1, 4\}$ and $\{1, 3\}$, counting rows from 1. By the preceding paragraph, one of the two terms is at most 2, and $|\Omega_{ab}(\tau)| \le 4\,(2^{k+1}+2) + 2 = 266$.

If $\lambda = n$, every term is at most 2, and $|\Omega_{ab}(\tau)| \le 10$.

If $\lambda = 0$, a term equals $\pm 2046$ only if the same constituent meets itself. Since no constituent is shared between codes, this requires $a = b$, and then, for $\nu \neq 0$, it happens only for $\nu = \pm 1$, where column~0 meets column~1, both $A$, and column~2 meets column~3, both $B$. The two trivial terms are $2046\,(-1)^{\epsilon_0 + \epsilon_1}$ and $2046\,(-1)^{\epsilon_2 + \epsilon_3}$, which cancel exactly when $\epsilon_0 + \epsilon_1 + \epsilon_2 + \epsilon_3$ is odd. All other terms at $\lambda = 0$ are at most 2, so $|\Omega_{ab}(\tau)| \le 10$ whenever $\tau \neq 0$ or $a \neq b$.
\end{proof}
The bound does not depend on the fifth constituent, on its label, or on whether it is balanced. Without the flip condition the theorem fails: with $\epsilon_0 + \epsilon_1 + \epsilon_2 + \epsilon_3$ even, the two trivial terms add, and correlation values of magnitude close to $2 \times 2046$ occur.
\fi

\subsection{Family Size}\label{app:iz10-size}\label{app:iz10-flip}\label{app:iz10-rep}\label{app:iz10-choice}

Each code uses three of the 1024 constituents, and none of these are shared across interleaved codes.  Hence there are at most $\lfloor 1024/3 \rfloor = 341$ codes.  However, a balance of 0 or 2 requires the constituent sequence $C$ to be balanced.  As a result, every code uses two balanced constituent sequences, $C$ and one of $A$ and $B$. Only 512 constituent sequences are balanced, so there can be at most $2^{m-2} = 256$ interleaved spreading codes, and this upper bound is attained by the parent family \PIZten.
\ifextended
The bound is attained with a common label $x$ in each code. For a given $x$, the 256 cosets $\{p, p+\delta\}$ of $\{0, \delta\}$ in $H$ each contain one balanced and one unbalanced constituent, since $\tr(\delta) = 1$. Of these cosets, 128 supply the pairs $(A, B)$, and the balanced elements of the other 128 supply the constituents $C$. Over the two values of $x$, this gives $2 \times 128 = 256$ codes that share no constituent and satisfy the conditions of Theorem~\ref{thm:iz10}. We verified numerically, over all pairs of these 256 codes and all shifts, that their balances are 0 or 2 and their even correlations are at most 266 in magnitude.

Without the balance requirement, each code uses three of the 1024 constituents, and no constituent is shared, so there are at most $\lfloor 1024/3 \rfloor = 341$ codes; a balance of 0 or 2, however, requires $C$ to be balanced, since an unbalanced $C$ leaves a balance of at least 58 in magnitude, and this reduces the family from 341 to 256 codes.
\fi

\section{The \IZter\ Family}\label{app:tert}\label{app:params}

The tertiary codes are truncated versions (windows) of sequences of a second design of the same kind employed to construct \IZtwo.  Thus the derivation of Appendix~\ref{app:iz2} applies here with a different set of parameters.

\paragraph{Definition.} Let $\alpha$ be a root of the primitive polynomial $f(x) = x^{10}+x^9+x^8+x^6+x^5+x+1$ and $\xi \in \GR(4,10)$ its Teichm\"uller lift, with minimal polynomial $m_\xi(x) = x^{10}+x^9+3x^8+x^6+3x^5+2x^4+3x+1$. Let
\[
\theta = 1+\alpha^5+\alpha^7, \qquad \tr(\theta) = 1, \quad T(\hat\theta) = 3,
\]
and $\beta = \xi(1+2\theta)$, with minimal polynomial $m_\beta(x) = x^{10}+x^9+x^8+2x^7+3x^6+3x^5+2x^3+x+3$, so that the underlying quaternary sequences satisfy~\eqref{eq:Q11T}. Let $H = \{y : b_5 = 0\}$, a hyperplane with $1 \in H$ and $\theta \notin H$. The parent family \PIZter\ consists of the $1024$ sequences
\[
v_{x,y}(t) = \MSB\bigl\{x\,3^t + T\bigl((1+2y)\beta^t\bigr)\bigr\}, \qquad x \in \{0,1\},\ y \in H,\ t = 0, 1, \dots, 2045.
\]
These choices were arrived at via numerical optimization aimed at lowering odd-correlation values.

\paragraph{Balance and Correlation.} Here $T(\hat\theta) = 3$ in place of $T(\hat\theta) = 1$ for \IZtwo, so the bracket in~\eqref{eq:qbal} becomes $1 + \imath(-1)^{x + \tr(y\theta)}$. The balance takes the same six values as for \IZtwo, $v_{x,y}$ is balanced if and only if $\tr\bigl((1+\theta)\,y\bigr) = 0$, that is, $b_0\oplus b_1\oplus b_4\oplus b_5\oplus b_8\oplus b_9 = 0$, and the even correlations take the same nine values $\{0, \pm 2, \pm 62, \pm 64, \pm 66\}$. These full-period properties do not carry over to truncated versions, so the tertiary codes of Family \IZter\ were selected by computer search (Section~\ref{sec:tert-sel}).

\ifextended
\paragraph{Derivation.} The derivations of Appendix~\ref{app:iz2} use the design only through $m$, the conditions $\tr(\theta) = 1$, $1 \in H$ and $\theta \notin H$, and the value $T(\hat\theta)$, which enters only through the bracket in~\eqref{eq:qbal} and through~\eqref{eq:phiclosed}. With $T(\hat\theta) = 3$, the bracket in~\eqref{eq:qbal} is $1 + \imath$ when $\tr(y\theta) = x$ and $1 - \imath$ otherwise. Since $(1-\imath)(1+\imath) = 2$ and $(1-\imath)(1-\imath) = -2\imath$, the binary balance is $\epsilon_x - 64\,\Re(a)$ when $\tr(y\theta) = x$ and $\epsilon_x - 64\,\Im(a)$ otherwise, with $a = \imath^{\,x+1-T(\hat y)}$ as in Appendix~\ref{app:iz2-bal}. The second term therefore vanishes exactly when $\tr(y) = \tr(y\theta)$, that is, when $\tr\bigl((1+\theta)y\bigr) = 0$; in general the condition is $\tr\bigl((1+\theta)y\bigr) = \tfrac12\bigl(3 - T(\hat\theta)\bigr)$. Here $\tr\bigl((1+\theta)\alpha^i\bigr) = 1$ exactly for $i \in \{0, 1, 4, 5, 8, 9\}$, which gives the stated parity check. The proof of~\eqref{eq:thmquat} and of the nine values in Appendix~\ref{app:iz2-bin} uses only that $T(\hat\theta)$ is odd, so it applies unchanged. In~\eqref{eq:Q11T}, the odd coefficients are at $O = \{0, 2, 5, 7, 8\}$, those equal to 3 at $\{2, 7\}$, and those equal to 2 at $\{3, 4, 6, 9, 10\}$, and the rule of Appendix~\ref{app:gr-bin} gives~\eqref{eq:U11T} and~\eqref{eq:V11T}. We confirmed numerically, for all 1024 sequences, the balance condition and, over all pairs and all shifts, the nine correlation values.
\fi

\ifextended
\section{Coherent Integration Over the 8~ms Secondary Period}\label{app:8ms}

This appendix supports the statement in Section~\ref{sec:results-afs210} on coherent integration over the 8~ms period of the 4-chip secondary code of AFS-Q.

\paragraph{Setting.} Let $L = 10\,230$ and consider two primary codes, of the same family, that are received and replicated over consecutive 2~ms periods, or blocks. Block $j$ of the received signal carries the sign $a_j = g_j s_j$, where $s_j$ is the secondary chip and $g_j$ the tertiary chip; $g_j$ is constant over the four blocks of one secondary period. The local replica extends over one secondary period, blocks $k = 0, 1, 2, 3$, with signs $b_k = s_k$. With the secondary code $1110$ written as $s = (-1, -1, -1, +1)$, up to a cyclic shift, its periodic autocorrelation $\sum_k s_k s_{k+m}$ is $4, 0, 0, 0$ for $m = 0, 1, 2, 3$.

For a relative delay of $m$ blocks plus $u$ chips, $0 \le u \le L - 1$, replica block $k$ overlaps the tail of received block $k + m$ and the head of received block $k + m + 1$. Let $A$ and $B$ be the two partial correlations of the primary codes over these two overlaps, that is, the two sums in~\eqref{eq:odd-def}, so that the even and odd correlations at shift $u$ are
\[
R(u) = A + B, \qquad \hat R(u) = A - B .
\]
The correlation over 8~ms is then
\begin{equation}\label{eq:8ms}
C_8 = \sum_{k=0}^{3} b_k\bigl(a_{k+m}\,A + a_{k+m+1}\,B\bigr).
\end{equation}

\paragraph{No tertiary transition.} If $g$ is constant over the five received blocks involved, then by the autocorrelation of the secondary code, $C_8 = \pm 4A$ for $m = 0$, $\pm 4B$ for $m = 3$, and $0$ otherwise.

\paragraph{One tertiary transition.} The five received blocks span at most two tertiary chips, so $g$ changes sign at most once among them. Evaluating~\eqref{eq:8ms} for the four values of $m$ and the four positions of a sign change gives, up to an overall sign, the outcomes listed in Table~\ref{tab:8ms}. Together with the case of no transition, there are seven distinct outcomes.

\begin{table}[htb]
\caption{The Seven Possible Outcomes of the 8~ms Correlation~\eqref{eq:8ms}, Up to Sign, in Terms of the Partial Correlations $A$, $B$ and of the Even and Odd Correlations $E = R(u) = A + B$ and $O = \hat R(u) = A - B$.}
\label{tab:8ms}
\centering
\begin{tblr}{colspec={Q[c]Q[c]Q[l]},
row{even}={white,font=\small},row{odd}={bg=black!10,font=\small},
row{1}={bg=black!20,font=\bfseries\small},hline{Z}={1pt,solid,black!60},rowsep=1pt,colsep=12pt}
In terms of $A$, $B$ & In terms of $E$, $O$ & Occurs \\
$0$ & $0$ & no transition, $m \in \{1, 2\}$ \\
$4A$ & $2E + 2O$ & $m = 0$ \\
$4B$ & $2E - 2O$ & $m = 3$ \\
$4A + 2B$ & $3E + O$ & with a transition \\
$2A + 4B$ & $3E - O$ & with a transition \\
$2A$ & $E + O$ & with a transition \\
$2B$ & $E - O$ & with a transition \\
\end{tblr}
\end{table}

In every outcome, the even correlation $E$ enters with a weight at least as large, in magnitude, as that of the odd correlation $O$. This is the statement made in Section~\ref{sec:results-afs210}.

\paragraph{Worst case.} Taking, for each outcome, the maximum magnitude over all shifts and all codes or pairs of codes, and normalizing by $4L$, the largest value is attained by the outcomes $3E \pm O$. For the LSIS codes and for \IZten\ it is $-28.85$ and $-29.27$~dB in autocorrelation, and $-26.54$ and $-28.16$~dB in cross-correlation, respectively. The outcomes $2E \pm 2O$ give $-29.59$ and $-30.04$~dB in autocorrelation and $-26.76$ and $-29.22$~dB in cross-correlation, and the outcomes $E \pm O$ are 6.02~dB lower than these.
\fi

\end{document}